\documentclass[twocolumn,twocolappendix]{aastex631}

\usepackage{amsmath}
\usepackage{enumitem}

\usepackage[symbol]{footmisc}

\newcommand\mh{\text{[M/H]}}
\newcommand\afe{\text{[$\alpha$/M]}}

\newcommand\Jr{$J_\mathrm{r}$}
\newcommand\Jz{$J_\mathrm{z}$}

\newcommand\Msol{$M_{\odot}$}
\newcommand\MCOD{$\rho_\star(\vec{J}, [\text{M/H}], [\alpha/\text{M}])$}

\newcommand{\mtot}{\ensuremath{2.1^{+1.1}_{-0.4} \times 10^{10}}}
\newcommand{\mloa}{\ensuremath{1.0^{+0.6}_{-0.3} \times 10^{10}}}
\newcommand{\mhia}{\ensuremath{0.46^{+0.30}_{-0.03} \times 10^{10}}}
\newcommand{\mgap}{\ensuremath{0.6^{+0.1}_{-0.1} \times 10^{10}}}
\newcommand{\hlratio}{\ensuremath{0.46^{+0.08}_{-0.10}}}
\newcommand{\bdratio}{\ensuremath{0.19^{+0.03}_{-0.04}}}

\newcommand{\mtotrem}{\ensuremath{0.7^{+0.3}_{-0.2} \times 10^{10}}}

\newcommand{\mtotinit}{\ensuremath{4.5^{+2.3}_{-1.0} \times 10^{10}}}

\newcommand{\mbaryonic}{\ensuremath{2.8^{+1.4}_{-0.6} \times 10^{10}}}

\newcommand{\mhtot}{\ensuremath{-0.15 \pm 0.05}}
\newcommand{\mhloa}{\ensuremath{0.00 \pm 0.05}}
\newcommand{\mhhia}{\ensuremath{-0.30 \pm 0.05}}

\newcommand{\JphiMW}{\ensuremath{-1270 \pm 50}}

\newcommand{\fcold}{\ensuremath{0.764^{+0.004}_{-0.013}}}
\newcommand{\fwarm}{\ensuremath{0.180^{+0.007}_{-0.001}}}
\newcommand{\fhot}{\ensuremath{0.043^{+0.004}_{-0.002}}}
\newcommand{\fcrot}{\ensuremath{0.013^{+0.001}_{-0.001}}}

\newcommand{\rscale}{\ensuremath{2.55^{+0.20}_{-0.07}}}
\newcommand{\rscaleloa}{\ensuremath{2.83^{+0.40}_{-0.07}}}
\newcommand{\rscalehia}{\ensuremath{1.92^{+0.05}_{-0.04}}}

\newcommand{\rhalf}{\ensuremath{5.91^{+0.02}_{-1.62}}}
\newcommand{\rhalfhia}{\ensuremath{4.33^{+0.04}_{-1.10}}}
\newcommand{\rhalfloa}{\ensuremath{6.51^{+0.10}_{-1.76}}}
\newcommand{\rhalfdirect}{\ensuremath{5.91}}

\newcommand{\rhalfexp}{\ensuremath{4.29}}

\newcommand{\ssigmatot}{\ensuremath{30.0^{+4.0}_{-5.6}}}
\newcommand{\ssigmaloa}{\ensuremath{16.1^{+2.3}_{-3.5}}}
\newcommand{\ssigmahia}{\ensuremath{4.3^{+0.2}_{-0.2}}}

\newcommand{\mhgradtot}{\ensuremath{-0.058^{+0.004}_{-0.006}}}
\newcommand{\mhgradloa}{\ensuremath{-0.072^{+0.004}_{-0.013}}}
\newcommand{\mhgradhia}{\ensuremath{-0.023^{+0.011}_{-0.007}}}

\newcommand{\zhalf}{\ensuremath{0.26^{+0.01}_{-0.07}}}
\newcommand{\zhalfloa}{\ensuremath{0.18^{+0.00}_{-0.05}}}
\newcommand{\zhalfhia}{\ensuremath{0.43^{+0.00}_{-0.05}}}
\newcommand{\zhalfdirect}{\ensuremath{0.26}}

\newcommand{\zhalfexp}{\ensuremath{0.19}}

\shorttitle{The Stellar Mass--Chemistry--Orbit Distribution of the Milky Way}
\shortauthors{Chiu et al.}

\begin{document}

\title{New Angles on the Milky Way: Weighing the Galaxy’s Stellar Mass in Chemistry-Orbit Space}

\author[0000-0001-5915-4264]{Camille Chiu}
\affiliation{Max-Planck-Institut f{\"u}r Astronomie, K{\"o}nigstuhl 17, D-69117 Heidelberg, Germany}
\affiliation{Department of Astronomy, Yale University, New Haven, CT 06520, USA}
\affiliation{Center for Astrophysics $\mid$ Harvard \& Smithsonian, 60 Garden St, Cambridge, MA 02138, USA}

\author[0000-0002-0572-8012]{Vedant Chandra}
\altaffiliation{NASA Hubble Fellow}
\affiliation{MIT Kavli Institute for Astrophysics and Space Research, 70 Vassar St, Cambridge, MA 02139, USA}
\affiliation{Center for Astrophysics $\mid$ Harvard \& Smithsonian, 60 Garden St, Cambridge, MA 02138, USA}
\affiliation{Max-Planck-Institut f{\"u}r Astronomie, K{\"o}nigstuhl 17, D-69117 Heidelberg, Germany}

\author[0000-0003-4996-9069]{Hans-Walter Rix}
\affiliation{Max-Planck-Institut f{\"u}r Astronomie, K{\"o}nigstuhl 17, D-69117 Heidelberg, Germany}

\author[0000-0003-2866-9403]{David W. Hogg}
\affiliation{Department of Physics, New York University, 726 Broadway, New York, NY 10012, USA}
\affiliation{Max-Planck-Institut f{\"u}r Astronomie, K{\"o}nigstuhl 17, D-69117 Heidelberg, Germany}
\affiliation{Center for Computational Astrophysics, Flatiron Institute, 162 Fifth Ave., New York, NY 10010, USA}

\author[0000-0002-6411-8695]{Neige Frankel}
\affiliation{Canadian Institute for Theoretical Astrophysics, University of Toronto, 60 St. George Street, Toronto, ON M5S 3H8, Canada}
\affiliation{Institute for Astronomy, University of Hawai`i, Honolulu, HI 96822, USA}

\correspondingauthor{Camille Chiu}
\email{cachiu@mpia.de}

\begin{abstract}
\noindent
The mass density distribution of the Milky Way's stars as a function of their orbit and chemical abundance encodes how our Galaxy's stellar population formed and evolved. Measuring this distribution is inherently difficult due to our dust-impeded, internal view of the Galaxy which imposes a strong spatial selection function; consequently, stars can only be seen at favorable orbital phases. We present a new method to correct for this incompleteness using an axisymmetric gravitational potential to transform from phase-space to action-angle coordinates. Assuming an underlying phase-mixed population, we estimate the expected fraction of stars observable for a given orbital action by applying the selection function for our {\it Gaia} DR3 giant sample. Dividing the observed stellar counts by this fraction yields the number of stars on the orbit, which we convert to stellar mass using isochrones weighted by the initial mass function, with ages from an empirical age-metallicity relation. The result is a nonparametric map of stellar mass as a function of orbit and chemistry, \MCOD. From this, we infer that the Milky Way has formed \mtotinit{}\Msol{} in stars, of which \mtot{}\Msol{} remains in living stars, including \mloa{}\Msol{} and \mhia{}\Msol{} in the chemically-defined low-$\alpha$ and high-$\alpha$ disks, respectively. Extrapolating the disk's \rscale{} kpc scale length inward, we estimate that $\sim30\%$ of the stellar mass lies on inner-Galaxy, midplane orbits invisible to the optical {\it Gaia} survey. Applying this methodology to upcoming optical-infrared surveys will enable us to map the entire Galactic disk and reconstruct the stellar mass assembly history of our Galaxy.
\end{abstract}


\section{Introduction} \label{sec:intro}

A comprehensive, compact, and quantitative description of a galaxy's stellar population can be constructed from a census of how many stars of what age and what chemical abundances reside on which orbits. In its complete form, this is represented as $\rho_\star(\vec{J}, \tau_{\rm age}, \mh, [\vec{X}/\text{M}])$, where $\vec{J}$ are the stars' orbital actions, $\tau_{\rm age}$ their ages, \mh{} their metallicity, and $[\vec{X}/\text{M}]$ their detailed element abundances. Given the practical difficulties of determining precise and consistent ages and detailed element abundances for vast samples of stars, one may want to resort to a more compact description, such as \MCOD, which we term the mass-chemistry-orbit distribution (`MCOD'). This still encodes much of the outcome of a galaxy's formation and evolution \citep[e.g.,][]{Bovy2012a, Hayden2015, BovyRix2016, Rix2013, Belokurov2022a, Conroy2022, Chandra2024}. At present, our own Milky Way is the only galaxy for which we can hope to derive such an MCOD. From the MCOD, one can derive basic integrated galaxy quantities including the total stellar mass, the metallicity distribution function $dM_\star/d\mh$, the angular momentum distribution $dM_\star/dL_z$, and the stellar half-mass radius $r_{1/2}$ as a function of metallicity. Such an MCOD enables the most direct comparison between observations of the Milky Way and cosmological simulations of galaxy formation and evolution \citep[e.g.,][]{Pillepich2018,PriceWhelan2021,Hopkins2023,Chandra2024,Myrtaj2026,Genina2026}.

The past decade has witnessed dramatic progress in observational data for the Milky Way's stellar population. Large spectroscopic surveys, such as SDSS-IV \& SDSS-V \citep{Blanton2017,Majewski2017,Kollmeier2026}, LAMOST \citep{Zhao2012}, GALAH \citep{Martell2017}, among others, have measured detailed chemical abundances for millions of stars across the Galaxy. Specifically, the \textit{Gaia} mission \citep{GaiaDR3} has revolutionized our view of the Galaxy by providing precise astrometry and radial velocities that yield full 6D phase-space information as well as low-resolution XP spectra from which robust metallicities \citep{Andrae2023} and $\alpha$-abundances \citep{Li2024} can be inferred for tens of millions of stars. We now have samples of $\gtrsim 10$ million stars with orbits and abundances spanning a large extent of orbits in the Galactic disk.

However, constructing an MCOD from these data is challenging because we can never observe all stars in the Milky Way. This is because any (inherently) magnitude-limited sample will be incomplete in two fundamental ways: (i) incomplete in \emph{orbital phase}, as the presence of interstellar dust and our heliocentric viewpoint mean that we only observe stars along the parts of their orbits where they are sufficiently bright and unobscured; and (ii) incomplete with respect to the \emph{stellar mass function} as giant-star samples, while luminous and observable to large distances, represent only a small, metallicity- and age-dependent fraction of the underlying stellar population. Any estimate of the Galaxy's global MCOD must model and correct for both of these effects.

Various approaches have recently been presented to tackle this problem. The first pursue selection function-corrected density fitting by fitting parametric spatial density profiles to mono-abundance(-age) populations, forward modeling the survey selection function to predict observed star counts \citep[][]{Bovy2012b,Bovy2012a,BovyRix2016,Mackereth2017,Lian2025,Imig2025}. The second divide the observed stellar density directly by the selection function in chemical and position bins to get a non-parametric density map. \citet{Lian2025} apply this to APOGEE to measure the Milky Way's radial profile, which they scale to match the local surface density measured by {\it Gaia}. Finally, other efforts employ orbit superposition methods in a fixed gravitational potential, integrating stellar orbits and assigning weights to match observed density distributions, effectively ``painting'' chemical abundances onto the orbital structure \citep{Khoperskov2025I, Khoperskov2025II, Khoperskov2025III}. These approaches have resulted in important constraints on the structure of the Milky Way's stellar population and differ in what sets the mass where a survey cannot see. In the first and third approaches, it is an assumed global density profile, while the second only measures the density where the survey has stars.

Here, we present a conceptually distinct approach to constructing the Galaxy's MCOD, one that exploits a fundamental property of stellar dynamics and the canonical orbit coordinates of actions ($\vec{J}$) and angles ($\vec{\theta}$). For a phase-mixed stellar population, i.e., one that has had sufficient time to spread uniformly along its orbit, the angle distribution of stars at a given action should be uniform. This is a direct consequence of Jeans theorem for any population in steady state \citep{Binney2008}. The key insight is that any \emph{observed} non-uniformity in the angle distribution must arise --- to first order --- directly from the selection function as dust, distance limits, and magnitude cuts render certain orbital phases observable and others unobservable.

We apply this idea to a sample of $\sim 11$ million giant stars from \textit{Gaia} DR3 with full 6D phase-space coordinates and XP-derived bulk metallicities and $\alpha$-abundances \citep{Andrae2023,Li2024,Chandra2024}. For stars of a certain orbit (action, $\vec{J}$) and chemistry (\mh{}, \afe{}), we estimate the fraction of stars that should enter our stellar sample. This fraction depends on (i) the sample selection function, which we empirically model to include the \textit{Gaia} scanning law, magnitude limits, 3D dust extinction, and sample selection cuts; and (ii) how many of these stars are luminous giants, which we obtain by integrating along a stellar isochrone weighted by the initial mass function and chosen using an empirical age-metallicity relation from subgiant observations by \citet{Xiang2022}. The variation of this fraction along the orbit is what produces the observed non-uniform angle distribution. Dividing the observed number of stars by this modeled fraction yields the total number of stars on the orbit (see Equation \ref{Eq:nstar}), and multiplying by the mean stellar mass per star then gives the total stellar mass. The agreement of the complex shape of the observed and modeled angle distributions, which does not affect the mass estimate, provides an independent check of our modeled selection function.

This approach offers several advantages. Like \citet{Lian2025}, it does not require adopting any parametric forms for the Milky Way's stellar structure. In our methodology, the selection function correction happens along orbits rather than position, naturally handling the orbital-phase incompleteness that plagues magnitude-limited samples. It then directly yields the MCOD in action coordinates, which are especially suited for comparison with simulations. This method does rest on several assumptions. One assumption, beyond phase-mixedness, is the adoption of an integrable (i.e., axisymmetric) gravitational potential for computing actions and angles, and we test how up- and down-scaling the disk mass of the potential changes our results in Appendix \ref{app:potential}. Second, this approach also assumes that all relevant (i.e., massive) orbits are observed at least during the most favorable orbital phases; orbits with no stars observed will get zero mass. This assumption fails in the inner regions of the Galaxy, where dust obscures circular orbits on the midplane at every orbital phase. Extrapolating an exponential disk profile to the inner regions, we estimate that we are missing $\sim 30\%$ of the total stellar mass. This is an inherent limitation of our data given the optical nature of {\it Gaia}, and applying this technique to upcoming infrared surveys will give us a more complete picture of the inner Milky Way.

A schematic summary of our method is presented in Figure \ref{fig:2_schematic}. We begin by describing our \textit{Gaia}-based giant sample with XP-derived abundances (\S\ref{sec:data}). We present our methodology, namely the transformation to action-angle coordinates, the construction of the selection function including 3D dust maps, and the inference of stellar masses by comparing the predicted and observed angle distributions for stars in a given action-metallicity ($\vec{J}, \mh, \afe$) patch (\S\ref{sec:methods}). We then present our measurements of the Milky Way's MCOD which we use to derive integrated quantities and contextualize our Galaxy in the broader population of observed galaxies (\S\ref{sec:results}). To conclude, we compare our results to the literature, discuss the limitations of our method, and ways that subsequent work could address these (\S\ref{sec:discussion}) before listing a summary of our work and future prospects (\S\ref{sec:conclusion}).

\section{Data} \label{sec:data}

Our stellar dataset combines {\it Gaia} DR3 astrometry and radial velocity data with stellar metallicities from \cite{Andrae2023} and \citet{Li2024} and distances from \cite{Zhang2023} and \cite{BJ2021}. We briefly outline the data below, but refer the reader to \cite{Chandra2024} for more details. 

We use the ``XGBoost'' stellar bulk metallicities, \mh{}, measured by \cite{Andrae2023}. This ``XGBoost'' model infers stellar metallicities, effective temperatures, and surface gravities for $\sim 175$ million stars from low-resolution XP {\it Gaia} DR3 spectra using a data-driven approach trained on cross-matched APOGEE DR17 data \citep{Apogee2022} and a very metal-poor sample from \cite{Li2022a}. We complement this with alpha abundances, \afe, from \cite{Li2024}, who similarly train a neural network-based regression model on APOGEE DR17 data to infer stellar properties from XP {\it Gaia} DR3 spectra. In lieu of {\it Gaia} parallax measurements, we adopt the distances of \cite{Zhang2023}. This catalog forward models {\it Gaia} XP spectra, supplemented by 2MASS and WISE photometry, to determine stellar parameters, distances, and extinctions for the 220 million stars with XP spectra. We only use distances for stars with the highest quality fits (\texttt{quality\_flag == 0}), which encompasses $\sim$80\% of our giant stars. For the remaining stars, we supplement with geometric distance measurements from \cite{BJ2021}. These distances are based on {\it Gaia} DR3 parallax measurements, but estimated using a Bayesian approach with a direction-dependent prior informed by a 3D stellar spatial density model (see \S\ref{ssec:future} for further discussion).

We apply several selection criteria for the creation of a clean giant sample (see \citealt{Chandra2024} and \citealt{Andrae2023}):
\begin{enumerate}
    \setlength\itemsep{0em}
    \item \texttt{radial\_velocity NOT NULL}
    \item \texttt{phot\_bp\_mean\_mag < 16.5}
    \item \texttt{6 < phot\_g\_mean\_mag < 16}
    \item \texttt{$\varpi / \sigma_\varpi$ > 4}
    \item \texttt{teff\_xgboost < 5200}
    \item \texttt{logg\_xgboost < 3.5}
    \item $M_{W1} > -0.3 - 0.006 \cdot (5500 - \texttt{teff\_xgboost})$
    \item $M_{W1} > - 0.01 \cdot (5300 - \texttt{teff\_xgboost})$
    \item $(G - W_2) < 0.2 + 0.77(BP - W_1)$
\end{enumerate}

where $\varpi, \sigma_\varpi$ are the {\it Gaia} DR3 zero-point corrected parallax and parallax error, respectively \citep{Lindegren2021}; \texttt{teff\_xgboost, logg\_xgboost} the effective temperature and surface gravity determined from the ``XGBoost'' model of \cite{Andrae2023}; and $M_{W1}$ the absolute magnitude in the Wide-field Infrared Survey Explorer (WISE) W1 passband \citep{wise}. These criteria serve to isolate giant stars with radial velocities, reliable parallaxes, and robust metallicities. These sample selection cuts will prove important for the creation of a selection function representative of our dataset (\S\ref{ssec:sf}).

\begin{figure}[ht!]
    \centering
    \includegraphics[width = \columnwidth]{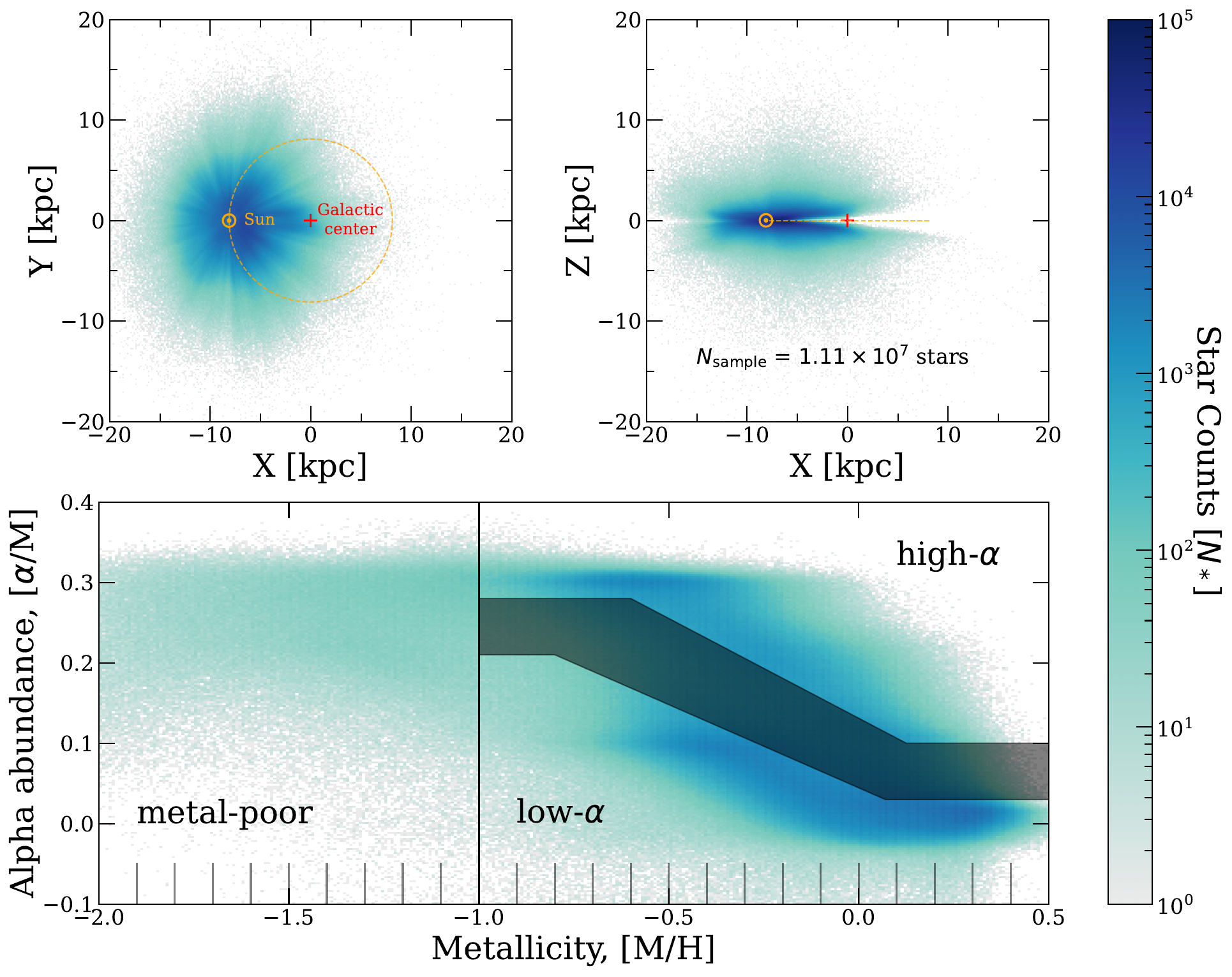}
    \caption{The spatial distribution of our {\it Gaia} stellar sample ({\it upper panels}) and its $\afe$--$\mh$ distribution ({\it lower panel}) as described in \S\ref{sec:data}. In the upper panels, the spatial selection effects due to the sample's magnitude limit, exacerbated by dust extinction near the Galactic midplane, are apparent. The yellow symbol represents the location of the Sun and its orbit (approximated as circular), and the red symbol denotes the Galactic center. In the bottom panel, the darkened band separates the chemically-defined low- and high-$\alpha$ disk. Stars with $\mh \leq -1$ regardless of \afe{} are designated as metal-poor. The vertical tick marks denote the bulk metallicity bins used in our modeling (see \S\ref{sssec:practical}).}
    \label{fig:1_data}
\end{figure}

As our method relies on the assumption of a phase-mixed stellar population, we eliminate stars whose orbits do not trace the gravitational potential of the Milky Way. Our dataset is cross-matched with the globular cluster members of \cite{Vasiliev2021}, and we eliminate the 6,177 stars with a membership probability $> 0.01$ from the sample. The \cite{Andrae2023} sample also contains a small number of stars that appear to be metal-poor giants confined to the midplane of the Milky Way. However, these are predominantly highly-reddened hot stars with unreliable XP-based metallicities --- we excise these faint stars with $BP > 14.5$,  $\mh{} < -1.0$, and highly-circular $\eta \equiv
\frac{L_z}{L_c} > 0.98$ orbits, removing 1,040 stars in total. Our final cleaned sample consists of $\sim 11$  million giant stars with bulk metallicities (\mh{}), alpha-abundances (\afe{}), and full 6D phase-space information (see Figure \ref{fig:1_data}). 

\section{Methods} \label{sec:methods}

\begin{figure}
    \centering
    \includegraphics[width=\columnwidth]{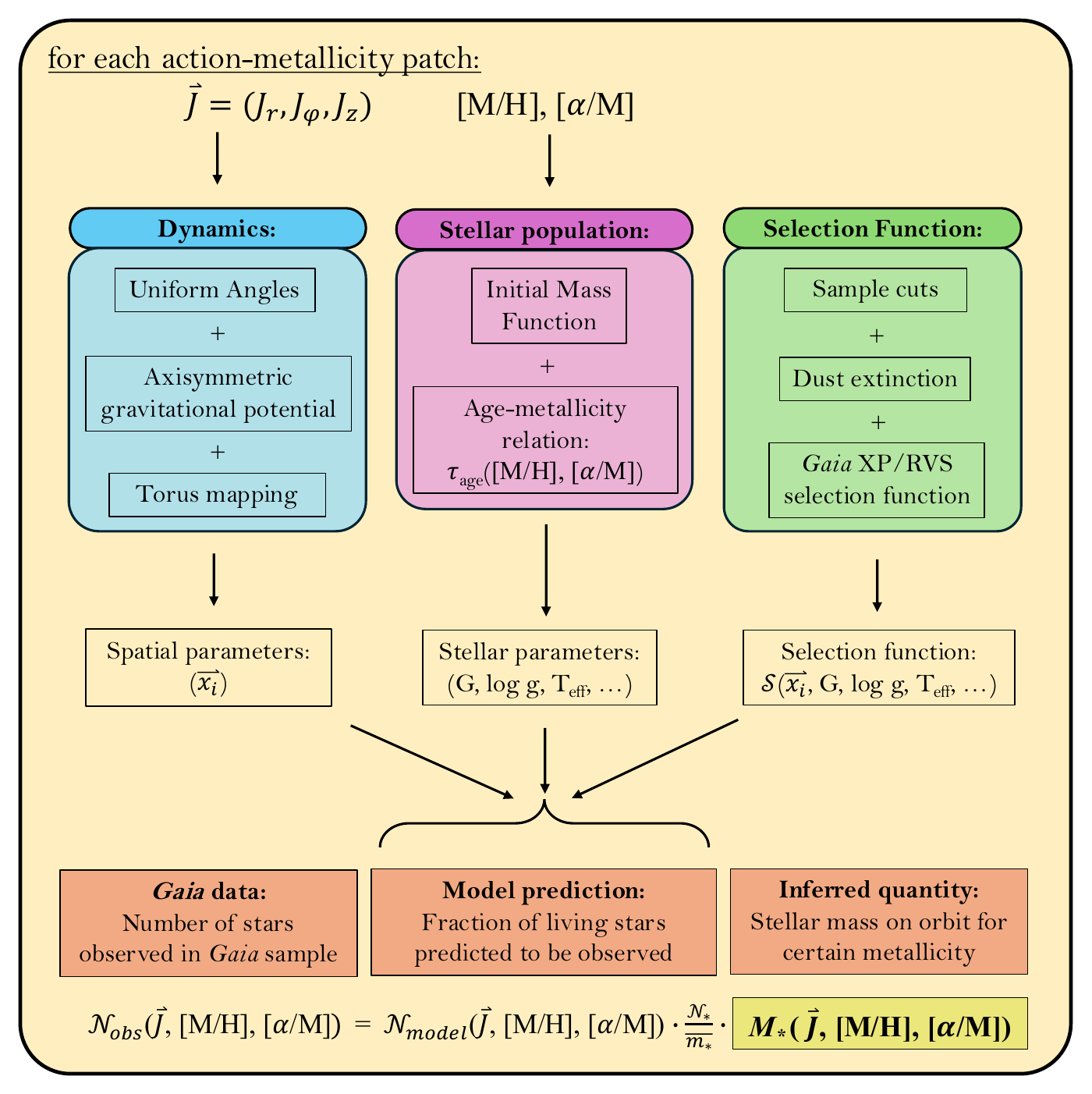}
    \caption{Schematic representation of our methodology to determine $M_\star(\vec{J}, \mh, \afe)$, quantifying how much stellar mass is present on orbit $\vec{J}$ for a stellar population of chemical abundance $(\mh, \afe)$, as described in \S\ref{sec:methods}.}
    \label{fig:2_schematic}
\end{figure}

We now present a new method to infer the Milky Way's MCOD, \MCOD, from our {\it Gaia} DR3 sample of giant stars (see Figure \ref{fig:2_schematic}). We begin by listing the key assumptions underlying our approach (\S\ref{ssec:assumptions}). We then describe the transformation to action-angle coordinates (\S\ref{ssec:actionangle}) and the construction of the selection function (\S\ref{ssec:sf}), including a rigorous treatment of interstellar dust (\S\ref{ssec:dust}). We end by describing the actual implementation and inference of stellar masses at any given patch in orbit (action, $\vec{J}$) and chemical abundance (\mh{}, \afe{}) space (\S\ref{ssec:inference}).

\subsection{Approach and Assumptions} \label{ssec:assumptions}

The two main challenges in measuring the Milky Way's MCOD are that any observed stellar subsample is incomplete in orbital phase and in the stellar mass function (see Figure \ref{fig:4_sf}).

To address the first challenge, we exploit a basic property of stellar systems in steady state. In an axisymmetric gravitational potential, the natural phase-space coordinates are actions $\vec{J} = (J_r, J_z, J_\phi)$ and angles $\vec{\theta} = (\theta_r, \theta_z, \theta_\phi)$. The actions are integrals of motion that label orbits (and thus are invariant over time), while the angles describe the specific orbital phase a star is at along said orbit (increasing linearly with time). By Jeans theorem, the phase-space distribution function of a system in steady state depends only on the integrals of motion, that is, on its actions but not its angles. Thus, for a stellar population in steady state, the angle distribution at fixed action must be uniform. This holds true for any population older than a few orbital periods as they have phase-mixed into this state, which encompasses essentially all disk and nearby halo stars. The selection function then predicts the angle distribution we should observe on each orbit (\S\ref{ssec:sf}), and comparing it with the observed angle distribution gives the stellar mass on the orbit (\S\ref{sssec:practical}).

As for the second challenge, we correct for the luminosity observational bias by applying the survey selection function to stellar isochrones weighted by the initial mass function (IMF). This allows us to estimate the amount of stellar mass contributed by stars in different evolutionary phases including the ones we are unable to observe, such as main sequence stars and stellar remnants. From this, we can recover the full underlying stellar population from our subsample of giant stars.

This approach rests on the following assumptions, whose validity and limitations are further discussed in \S\ref{ssec:limitations}:
\begin{enumerate}
    \item \textit{Phase mixing.} Stars on a given orbit are uniformly distributed in orbital phase. This is well-satisfied for disk stars older than $\sim$1~Gyr and for halo stars, which have had many Gyr to phase-mix \citep{Binney2008}. We exclude known non-phase-mixed structures such as globular clusters from our sample \citep{Vasiliev2021}.
    \item \textit{Orbital coverage.} Our method can only assign mass to orbits with at least one observed star. We assume that, for any orbit whose stellar population contributes significantly to the MCOD, at least a few orbital phases place stars in regions where they could be observed. This assumption can and does fail for orbits confined entirely to heavily obscured regions, such as the inner Galactic midplane. We observe and discuss this further in \S\ref{ssec:profiles}.
    \item \textit{Integrable potential.} Computing action-angle coordinates requires adopting a gravitational potential \citep{Binney2008}. We assume a steady-state axisymmetric potential, which renders the system integrable and makes actions well-defined. The Milky Way's bar and spiral structure introduce known non-axisymmetric perturbations, which we assume are modest for the bulk of the stellar disk.
    \item \textit{Universal IMF.} To convert from observed giant star counts to total stellar mass, we assume a universal IMF \citep{Bastian2010}. We adopt the \citet{Kroupa2001} double power law IMF throughout and validate our IMF-weighted isochrones using dwarf galaxies in Appendix \ref{app:dust_imf}.
    \item \textit{Age-metallicity relation.} For stars of a given metallicity and $\alpha$-abundance, we assign a characteristic age from an empirical age-metallicity relation based on subgiants from \citet[][see Appendix \ref{app:ages}]{Xiang2022}. This age determines which isochrone we use to model the stellar population.
\end{enumerate}

\subsection{Action-Angle Coordinates} \label{ssec:actionangle}

Our approach rests on the transformation from phase-space to action-angle coordinates \citep[e.g.][]{Binney2008}. The three actions $\vec{J} = (J_r, J_z, J_\phi)$ describe the type of orbit a star is on and are invariant over time. The radial action $J_r$ measures the amplitude of the radial oscillations, where circular orbits have $J_r = 0$ and highly eccentric orbits have large $J_r$. The vertical action $J_z$ measures the amplitude of the vertical oscillations above and below the plane of the disk, where on-plane orbits have $J_z = 0$ and orbits that oscillate above and below the plane have large $J_z$. The azimuthal action $J_\phi = L_z$ is simply the vertical component of the angular momentum, whose magnitude is related to the guiding radius of the orbit and whose direction corresponds to the sense of rotation around the Galactic center. In this work, we take negative $J_\phi$ to correspond to prograde orbits (i.e., the bulk of the disk) and positive $J_\phi$ to be retrograde orbits. The conjugate angles $\vec{\theta} = (\theta_r, \theta_z, \theta_\phi)$ describe the orbital phase of the star along its periodic motion in each direction. Each angle increases linearly with time, and one oscillation corresponds to $0$ to $2\pi$. In this work, we exploit the fact that a phase-mixed population will have a uniformly distributed angle distribution on $[0, 2\pi)^3$ for each action $\vec{J}$.

For each star in our stellar sample, we use the \texttt{ActionFinder} class in the \texttt{agama} package \citep{Vasiliev2019} to transform its 6D phase-space coordinates $(\vec{x}, \vec{v})$ into the corresponding actions $\vec{J} = (J_r, J_z, J_\phi)$ and angles $\vec{\theta} = (\theta_r, \theta_z, \theta_\phi)$. We adopt the \texttt{MWPotential2022} Milky Way potential from \texttt{gala} \citep{gala}, which consists of three parts: a spherical nucleus and bulge \citep{Hernquist1990}, a three-component Miyamoto-Nagai disk \citep{Miyamoto1975}, and an NFW dark matter halo \citep{Navarro1996}. We discuss the limitations of using an axisymmetric potential in \S\ref{ssec:limitations} and explore the sensitivity of our results to the choice of potential in Appendix \ref{app:potential}.

\begin{figure*}[ht!] 
    \centering
    \includegraphics[width = \textwidth]{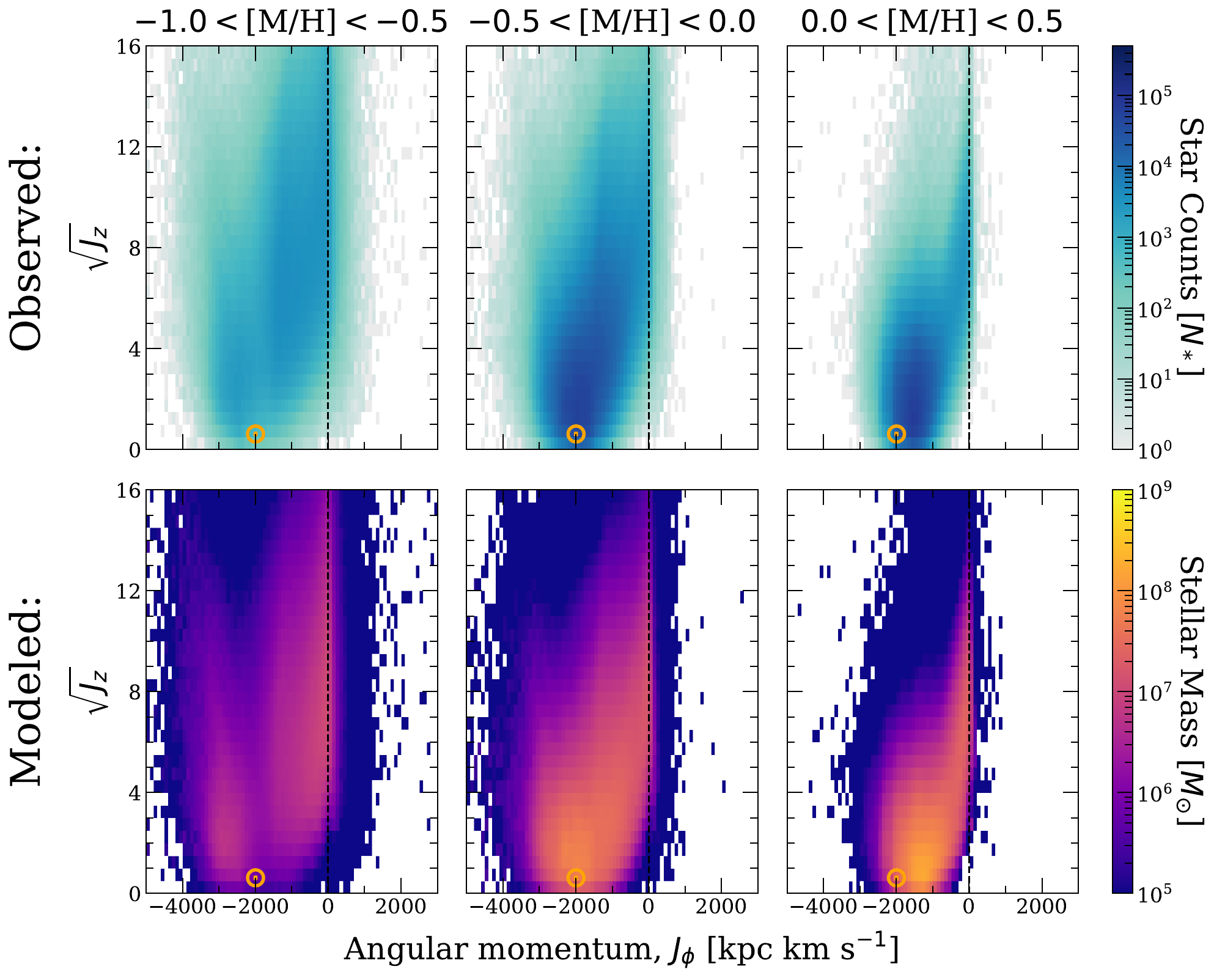}
    \caption{Comparison of our giant sample with our selection function-corrected Milky Way MCOD in orbital action space (marginalized over $\sqrt{J_r}$) shown in three metallicity bins. {\it Upper panels:} Our modeling input, the distribution of our $\sim$11 million star {\it Gaia} giant sample (\S\ref{sec:data}). {\it Lower panel:} The results of our modeling approach after accounting for selection and stellar population biases (\S\ref{sec:methods}), the distribution of stellar \emph{mass} our Galaxy has in orbit-chemistry space, \MCOD{} (\S\ref{sec:results}).}
    \label{fig:3_action}
\end{figure*}

The top panels of Figure~\ref{fig:3_action} show the action distributions of our stellar sample as a function of metallicity which cleanly separate the familiar components of the Milky Way in action space. The halo and proto-galaxy sit at low metallicity with large vertical action and low angular momentum. The high-$\alpha$ population has modest angular momentum while the low-$\alpha$ disk has low vertical actions \citep[e.g.,][]{Chandra2024}.

For our approach, we will also need to map the inverse. Given a set of actions $\vec{J}$ and angles $\vec{\theta}$, we map the corresponding positions and velocities $(\vec{x}, \vec{v})$ through {\it torus mapping} \citep{Binney2008,Sanders2016}. This technique constructs an orbital torus, i.e., the 3D surface in 6D phase space traced by a star of given $\vec{J}$, and locates the point on the torus corresponding to $\vec{\theta}$. The \texttt{agama} package implements this through the \texttt{ActionMapper} class, which numerically constructs the torus for an orbit given the adopted potential. We use this to predict $\vec{x}(\vec{\theta} \mid \vec{J})$, which we pass through our selection function to determine which orbital phases $\vec{\theta}$ are observable on orbit $\vec{J}$. We check the accuracy of the inverse mapping by transforming our data to action-angle coordinates and then back to phase-space coordinates. We find that the spatial, radial, and vertical profiles of the original data are well-reproduced with the recovered data. Only $\sim5\%$ of recovered stars are offset by more than 100 pc, with the largest offset being stars in the inner Galaxy with highly radial orbits (no angular momentum; moderate/high radial and vertical actions).

\subsection{Selection Function} \label{ssec:sf}

\begin{figure*}[ht]
    \centering
    \includegraphics[width=0.9\textwidth]{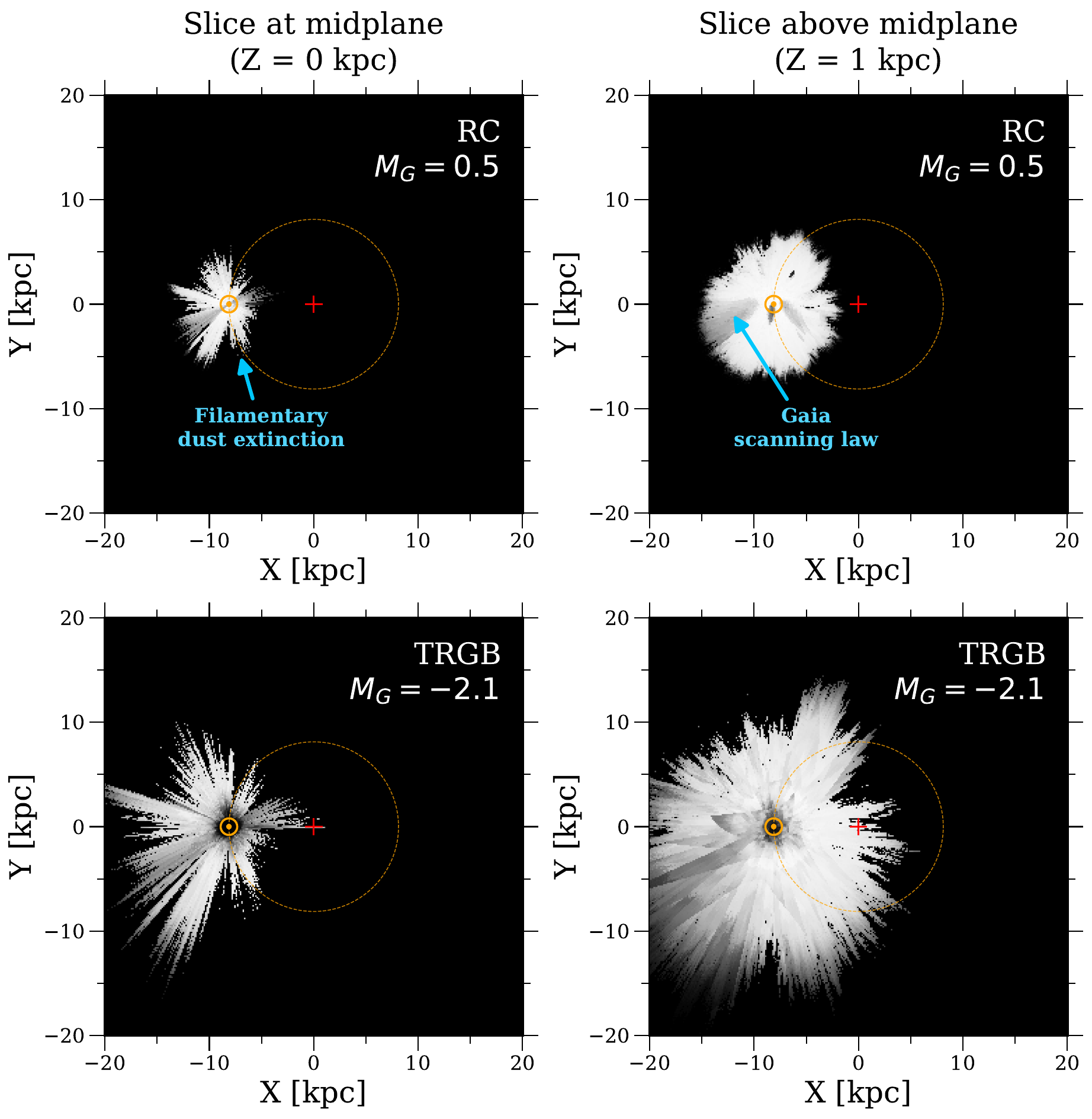}
    \caption{The selection function in Galactocentric Cartesian coordinates (X-Y), for two different slices in Galactic Z (midplane on the left panels; 1 kpc above on the right) for stars of two different luminosities (red clump stars in the upper panels; tip of the red giant branch in the lower). The imprint of dust extinction is clearly visible, particularly toward the Galactic center and along the disk plane. To predict the number of stars observed on any given orbit, this selection probability is marginalized over stellar evolutionary phases, weighted by the IMF.}
    \label{fig:4_sf}
\end{figure*}

The selection function $\mathcal{S}$ encodes the probability that a star with given stellar properties appears in our observed sample \citep[see Figure \ref{fig:4_sf};][]{Rix2021}. We want to know $\mathcal{S}$ as a function of model-predictable properties of the star. In our case, this is (i) the star's 3D position in the Galaxy ($\vec{x}$), from torus mapping, which sets the star's sky position, distance modulus, and extinction; and (ii) the star's equivalent evolutionary phase (EEP) along a stellar isochrone which sets the star's stellar properties (e.g., absolute magnitudes, color, $T_{\rm eff}$, $\log g$). The isochrone metallicity matches the (\mh{}, \afe{})-bin under consideration, and the age is determined from the empirical age-metallicity relation (see \S\ref{ssec:assumptions}, Appendix \ref{app:ages}).

From this, we model the selection function of our stellar sample (\S\ref{sec:data}) as the product of four components:
\begin{equation}
\begin{split}
\mathcal{S}(\vec{x}, \mathrm{EEP} \mid \, &\mh, \afe) = \mathcal{S}_{\rm XP \times RVS}(\ell, b, G, G-RP) \times \\ &\mathcal{S}_{\rm WISE}(\ell, b, G, G-RP) \times \\ &\mathcal{S}_{\rm AspGap}(\ell, b, G, G-RP) \times \\
&\mathcal{S}_\mathrm{cuts}(G, BP, W_1, W_2, M_{W1}, T_{\rm eff}, \log g, d).
\end{split}
\end{equation}

The first three factors describe whether a star at a given sky position and apparent magnitude has the data our sample requires: a radial velocity and XP spectra, WISE photometry, and robust chemical abundances. This is composed of three nested datasets, each measured as a binomial fraction, $k/n$. $\mathcal{S}_{\rm XP \times RVS}$ is the fraction of {\it Gaia} DR3 sources $6 \leq G \leq 16.5$ with both an XP spectrum and a radial velocity and depends implicitly on the {\it Gaia} scanning law and the magnitude limits of the RVS and XP instruments. $\mathcal{S}_{\rm WISE}$ is the fraction of those stars that have a CatWISE match \citep{Marocco2021} and thus appear in the \citet{Andrae2023} metallicity catalog ($\sim94\%$). This mainly affects saturated bright stars and stars near the inner Galactic plane where crowding is an issue due to the limited spatial resolution of WISE. $\mathcal{S}_{\rm AspGap}$ is the fraction of the resulting giants that have AspGap \afe{} chemical abundances in \citet{Li2024} ($\sim97\%$). We compute these fractions in 0.1~mag bins of $G$ and $G - RP$ as well as in on-sky HEALPix pixels of nside $= 16$ ($\sim 13$ deg$^{2}$). Most bins are sparsely populated, so we smooth by hierarchically shrinking bins towards their coarser parent pixels. Along $G$, we apply a Gaussian smoothing except near the faint end of the $\mathcal{S}_{\rm XP \times RVS}$ selection function, where we use a monotone fit so as to not smear out the sharp RVS cutoff. We choose the smoothing parameters by building the map on one random half of {\it Gaia} DR3 and validating it on the other, before building the final map from all the sources.

The last factor, $\mathcal{S}_\mathrm{cuts}$, encodes the sample selection criteria described in \S\ref{sec:data}. These cuts serve to isolate giant stars with reliable radial velocities, parallaxes, and metallicities. For each $\mathrm{EEP}$ point along the isochrone, we determine whether such a star would pass these cuts given its intrinsic properties ($T_{\rm eff}, \log g$; from the isochrone) and its apparent properties ($G, BP, RP, M_{\rm W1}, W_1, W_2$; from the isochrone and accounting for distance and extinction). The parallax cut is the only cut that is probabilistic. We use the distribution of {\it Gaia} DR3 parallax errors for stars with giant-like colors to empirically estimate the probability that stars would pass the parallax-over-error quality cut as a function of apparent magnitude, $G$, and distance, $d$: $P(\varpi / \sigma_\varpi > 4 \, \mid G, d)$.

\subsection{Extinction} \label{ssec:dust}

Dust extinction is a critical component of our selection function, as the sample selection involves cuts on apparent magnitudes in multiple passbands (\textit{Gaia} $G$, $G_\mathrm{BP}$, $G_\mathrm{RP}$; WISE $W1$, $W2$). Therefore, to accurately determine apparent magnitudes, we must determine the extinction in each band as a function of 3D position and stellar properties.

No single 3D dust map provides full-sky coverage to the distances probed by our stellar sample. We therefore combine three complementary maps to achieve full-sky coverage: Bayestar, which covers approximately three-quarters of the sky out to several kpc \citep{Green2019}; DECaPS, which provides coverage of the southern Galactic plane \citep{Decaps2025}; and Edenhofer, which has full-sky coverage but only out to 1.25 kpc \citep{Edenhofer2024}. We adopt the extinction curve $R(\lambda)$ from \citet{Zhang2023}, which is calibrated to the units of the Edenhofer map. To place all maps on a common scale, we compute the median ratio of extinction values in regions of overlap and apply a global scaling factor to the Bayestar and DECaPS maps.

Given the reddening $E$ at a position $\vec{x}$ from the combined dust map, we compute the extinction $A_X$ in each passband $X$ by integrating the extincted stellar flux through the filter transmission curve:
\begin{equation}
    A_X = -2.5 \log_{10} \left[ \frac{\int_0^{\infty} f_\lambda(\lambda) \, 10^{-0.4 \, E \, R(\lambda)} \, T_X(\lambda) \, \lambda \, d\lambda}{\int_0^{\infty} f_\lambda(\lambda) \, T_X(\lambda) \, \lambda \, d\lambda} \right]
\end{equation}
where $f_\lambda(\lambda)$ is the intrinsic stellar spectrum, $R(\lambda)$ the extinction curve, and $T_X(\lambda)$ the filter transmission. For the stellar spectra, we use the PHOENIX synthetic library, which is gridded in $T_\mathrm{eff}$, $\log g$, and $\mh$ \citep{Husser2013}. The \textit{Gaia} and WISE transmission curves are taken from the SVO Filter Profile Service \citep{wise,Rodrigo2020,Riello2021}.

This procedure outputs the extinction as a function of 3D position, stellar properties, and passband: $A_X(E(\vec{x}), T_\mathrm{eff}, \log g, \mh)$. In practice, we pre-compute a grid of extinction coefficients and interpolate as needed. We find good agreement when comparing the reddening values of globular clusters from our 3D dust map with literature values (see Appendix \ref{app:dust_imf}).

\subsection{Model Inference: Stellar Mass from Angle Distributions} \label{ssec:inference}

Having outlined the main components of our methodology, we now turn to the core part of our modeling: how to infer the stellar mass on a given orbit. For each patch in ($\vec{J}, \mh , \afe$)-space, we estimate the associated stellar mass by comparing the observed 3D angle distribution from our stellar sample to the predicted 3D angle distribution from our model, and then taking the IMF-weighted integral over the corresponding isochrone (see Figure \ref{fig:5_fitting}). We describe the mathematical details (\S\ref{sssec:formulation}), practical implementation (\S\ref{sssec:practical}), and our treatment of uncertainties (\S\ref{sssec:uncertainty}) below.

\subsubsection{Formulation}\label{sssec:formulation}

Consider a small patch in action space centered on $\bar{\vec{J}}$ with volume $\Delta V_J$ and a bin in the chemical space centered on $(\overline{\mh}, \overline{\afe})$. If this five-dimensional patch contains $\mathcal{N}_\star$ living stars and the angles are uniformly distributed (as the population is phase-mixed), the true number density of stars across all orbital angles is:
\begin{equation}
    n(\vec{J}, \vec{\theta}, m) = \frac{\mathcal{N}_\star}{\Delta V_J} \cdot \frac{\xi(m)}{(2\pi)^3},
\end{equation}

where $\xi(m)$ is the IMF normalized over the living stars of the population's isochrone such that $\int \xi(m) \, dm = 1$ integrated from 0.1 \Msol{} to the maximum initial stellar mass of the living population (i.e., at the end of the asymptotic giant branch). The factor $(2\pi)^{-3}$ reflects the uniform distribution over angles.

Then, the number of living stars we expect to observe at angle $\vec{\theta}$ is obtained by integrating over stellar mass, weighted by the selection function:
\begin{equation}\label{eq:Nmodel}
\begin{split}
    \mathcal{N}_\mathrm{model}&(\vec{\theta} \mid \mathcal{N}_\star, \bar{\vec{J}}, \overline{\mh}, \overline{\afe}) = \\
    &\quad \frac{\mathcal{N}_\star}{(2\pi)^3} \int \xi(m) \cdot \mathcal{S}\bigl(\vec{x}(\bar{\vec{J}}, \vec{\theta}), \mathrm{EEP}(m)\bigr) \, dm,
\end{split}
\end{equation}

where $\vec{x}(\bar{\vec{J}}, \vec{\theta})$ is the 3D spatial position corresponding to action $\bar{\vec{J}}$ and angle $\vec{\theta}$, obtained via torus mapping (\S\ref{ssec:actionangle}), and $\mathrm{EEP}(m)$ is the evolutionary phase for a star of initial mass $m$ at the corresponding $(\overline{\mh}, \overline{\afe})$ bin in chemical space. In reality, the integral over stellar mass will be dominated by the narrow range of stellar masses corresponding to stars where the selection function is non-zero. In our case, this encompasses giant stars close enough to the Sun to be observable by {\it Gaia}. 

By fitting the predicted angle distribution to the observed one (see \S\ref{sssec:practical}, \#\ref{implementation:fit}), we can estimate the number of living stars, $\mathcal{N}_\star$, in each action-metallicity patch. From this, we can convert to a stellar mass for the patch by multiplying by an average stellar mass per living star: $M_\star = \bar{m}_X \cdot \mathcal{N}_\star$, where $X$ denotes the present-day living, remnant, or initial stellar mass (see \S\ref{sssec:practical}, \#\ref{implementation:masses}).

\subsubsection{Implementation}\label{sssec:practical}

In practice, we evaluate these expressions in discrete action-metallicity patches, $(\bar{\vec{J}}, \overline{\mh}, \overline{\afe})$. Our action bins are created by dividing in $\vec{J} = (\sqrt{J_r}, \sqrt{J_z}, J_\phi)$-space (see Figure \ref{fig:3_action}). We choose to bin the radial and vertical actions in square-root space as this scales proportionally with the radial scale lengths and vertical scale heights of the orbits. Specifically, we use bins of width $0.5$ (kpc km s$^{-1}$)$^{1/2}$ over $0 \leq \sqrt{J_r}, \sqrt{J_z} \leq 16 {\rm~(kpc~km~s}^{-1})^{1/2}$, where the disk is most prominent, and 1 (kpc km s$^{-1}$)$^{1/2}$ width bins for $16 \leq \sqrt{J_r}, \sqrt{J_z} \leq 64$. For the azimuthal action, we use 100 kpc km s$^{-1}$ bins for $-5000 \leq J_\phi \leq 3000$. This binning covers the vast majority of our sample outlined in \S\ref{sec:data}, excluding $\sim 0.02\%$ of our $\sim11$ million stellar sample. For the metallicities, we split the bulk metallicity into 0.1 dex bins from $-2 \leq \mh \leq 0.5$. Due to the unreliability of \afe{} measurements for stars with $\mh \leq -1$, we only split stars into the chemically-defined low- and high-$\alpha$ disk for $\mh \geq -1$. This chemical division is taken from \citet{Viswanathan2025}, denoted by the darkened band in the bottom panel of Figure \ref{fig:1_data}. Stars within the band and with $\mh \leq -1$ are included in our total mass calculations, but are not part of either the low- or high-$\alpha$ disk. This results in patches in $(\bar{\vec{J}}, \overline{\mh}, \overline{\afe})$-space where all stars in a certain patch reside on a similar orbit (although perhaps at different orbital phases along said orbit) with similar chemical compositions. For each action-metallicity patch, we infer the associated stellar mass, $M_\star(\bar{\vec{J}}, \overline{\mh}, \overline{\afe})$, as follows:

\begin{enumerate}[leftmargin=0pt, itemindent=2em, labelsep=0.5em]
    \item \textit{Construct angle grid.} We create a uniform 3D grid of angles $\vec{\theta}_i$ with $N_\theta$ ($\sim 20$) points along each axis such that $i \in [1, \ldots, N_\theta^3]$. Each grid point is sampled randomly within its cell to avoid aliasing. We test using different $N_\theta$ resolutions and $\vec{J}$ binning schemes to ensure that our results are grid-independent past a certain resolution.
    
    \item \textit{Map angles to positions.} Given the action $\bar{\vec{J}}$ of the patch, we use the \texttt{agama} \texttt{ActionMapper} to compute the corresponding spatial position for each angle $\vec{\theta}_i$: $(\vec{\theta}_i, \bar{\vec{J}}) \to \vec{x}_i = (\ell, b, d)_i$. In practice, we randomly sample $\sim 10 \times N_\theta$ actions within the action patch to get the full range of orbits in the patch.
    
    \item \textit{Select isochrone.} We select a MIST isochrone at the bulk metallicity $\overline{\mh}$ and alpha enhancement ($\afe = 0$ for low-$\alpha$; $\afe = 0.2$ for high-$\alpha$) of the patch. The characteristic age of the isochrone is set by the empirical age-metallicity relation $\tau(\overline{\mh}, \overline{\afe})$ (see Appendix~\ref{app:ages} for more details).
    
    \item \textit{Sample stellar mass function.} We create a grid of evolutionary phases $\mathrm{EEP}_j$ spanning the isochrone, with $j \in [1, \ldots, N_\mathrm{EEP}]$. Each EEP corresponds to an initial stellar mass $m_j$. We assign IMF weights $w_j = \xi(m_j) \cdot \Delta m_j$, where $\xi(m_j)$ is the IMF evaluated at stellar mass $m_j$ and $\Delta m_j$ is the mass interval around $m_j$. The weights are normalized such that $\sum_j w_j = 1$ over the living isochrone (from 0.1 \Msol{} to maximum initial stellar mass of the living population, located at the end of the AGB).
    
    \item \textit{Evaluate selection function.} For each combination of angle $\vec{\theta}_i$ (with corresponding position $\vec{x}_i$) and evolutionary phase $\mathrm{EEP}_j$, we evaluate the selection function $\mathcal{S}(\vec{x}_i, \mathrm{EEP}_j)$ using the methods of \S\ref{ssec:sf}--\ref{ssec:dust}.
    
    \item \textit{Compute predicted angle distribution.} The probability that a living star in the patch is observed at angle $\vec{\theta}_i$, marginalized over the IMF, is:
    \begin{equation}
        p(\vec{\theta}_i \mid \bar{\vec{J}}, \overline{\mh}, \overline{\afe}) = \frac{1}{N_\theta^3} \sum_{j=1}^{N_\mathrm{EEP}} \mathcal{S}(\vec{x}_i, \mathrm{EEP}_j) \, w_j ,
    \end{equation}

    which we will shorten to $p(\vec{\theta}_i)$ for brevity.
    
    The predicted number of observable stars is then determined by multiplying by the true number of living stars on that action-metallicity patch, $\mathcal{N}_\star$:
    \begin{equation}
        \mathcal{N}_\mathrm{model}(\vec{\theta}_i \mid \mathcal{N}_\star, \bar{\vec{J}}, \overline{\mh}, \overline{\afe}) = \mathcal{N}_\star \cdot p(\vec{\theta}_i)
    \end{equation}
    
    This is the discrete form of Eq.~\ref{eq:Nmodel}.
    
    \item \textit{Count observed angle distribution.} We bin the observed stars in the action-metallicity patch by angle, constructing the histogram $\mathcal{N}_\mathrm{obs}(\vec{\theta}_i \mid \bar{\vec{J}}, \overline{\mh}, \overline{\afe})$.
    
    \item\label{implementation:fit} \textit{Fit for total number of stars.} We model the observed counts in each angle cell as Poisson draws with mean $\mathcal{N}_{\mathrm{model}}(\vec{\theta}_i \mid \mathcal{N}_\star)$, and determine $\mathcal{N}_\star$ by maximizing the Poisson log-likelihood \citep[e.g.,][]{Cash1979}:
    \begin{equation}
        \ln \mathcal{L} = \sum_{i} \left[ d_i \ln m_i - m_i - \ln(d_i!) \right]
    \end{equation}
    where $d_i = \mathcal{N}_\mathrm{obs}(\vec{\theta}_i)$ and $m_i = \mathcal{N}_\mathrm{model}(\vec{\theta}_i \mid \mathcal{N}_\star)$. We note that the maximum likelihood is simply the ratio of the observed counts to the modeled fraction observed such that:
    \begin{equation}\label{Eq:nstar}
        \mathcal{N}_\star = \frac{\sum_i \mathcal{N}_{\rm obs}(\vec{\theta}_i)}{\sum_i p(\vec{\theta}_i)},
    \end{equation}
    where the numerator is the total number of observed stars in the action-metallicity patch and the denominator is the fraction of the orbit's living stars that would make it into the sample. The shape of the angle distribution therefore does not set $\mathcal{N}_\star$ and is only used as an independent test of our assumption of phase-mixedness and our selection function.

    \item\label{implementation:masses} \textit{Compute stellar mass of patch.} From this, we compute three stellar masses:
    
    (i) The total present-day stellar mass associated with the action-metallicity patch is:
    \begin{equation}
        M_\star(\bar{\vec{J}}, \overline{\mh}, \overline{\afe}) = \mathcal{N}_\star \cdot \bar{m}_\star,
    \end{equation}
    where $\bar{m}_\star$ is the IMF-weighted mean stellar mass per star computed from the \citet{Kroupa2001} IMF, $\xi(m)$:
    \begin{equation}
        \bar{m}_\star = \frac{\int m_\star(m) \cdot \xi(m) \, dm}{\int \xi(m) \, dm},
    \end{equation}
    where $m_\star(m)$ is the present-day mass of a star with initial mass $m$. Both integrals are evaluated over the living population masses from $0.1$ \Msol{} to $m_{\rm max}$, the maximum living initial mass (at the end of the AGB) for the corresponding isochrone.
     
    (ii) The total remnant stellar mass associated with the action-metallicity patch is:
    \begin{equation}
        M_{\rm remnant}(\bar{\vec{J}}, \overline{\mh}, \overline{\afe}) = \mathcal{N}_\star \cdot \bar{m}_{\rm remnant},
    \end{equation}
    where $\bar{m}_{\rm remnant}$ is the IMF-weighted mean remnant stellar mass per living star:
    \begin{equation}
        \bar{m}_{\rm remnant} = \frac{\int m_{\rm remnant}(m) \cdot \xi(m) \, dm}{\int \xi(m) \, dm},
    \end{equation}
    where $m_{\rm remnant}(m)$ is the remnant mass of a star with initial mass $m$ computed from the initial-final mass relation \citep[IFMR,][]{Hosek2020}. The numerator is evaluated from the end of the AGB to 100 \Msol{} and the denominator is evaluated from 0.1 \Msol{} to the end of the AGB to convert between living counts and remnant mass.

    (iii) The total initial stellar mass associated with the action-metallicity patch is:
    \begin{equation}
        M_{\rm init}(\bar{\vec{J}}, \overline{\mh}, \overline{\afe}) = \mathcal{N}_\star \cdot \bar{m}_{\rm init},
    \end{equation}
    where $\bar{m}_{\rm init}$ is the IMF-weighted mean initial stellar mass per living star:
    \begin{equation}
        \bar{m}_{\rm init} = \frac{\int m \cdot \xi(m) \, dm}{\int \xi(m) \, dm},
    \end{equation}
    where the numerator is evaluated from 0.1 to 100 \Msol{} and the denominator is evaluated from 0.1 \Msol{} to the end of the AGB to convert between living counts and initial mass.
\end{enumerate}

\begin{figure*}[ht!]
    \centering
    \includegraphics[width=0.6\textwidth]{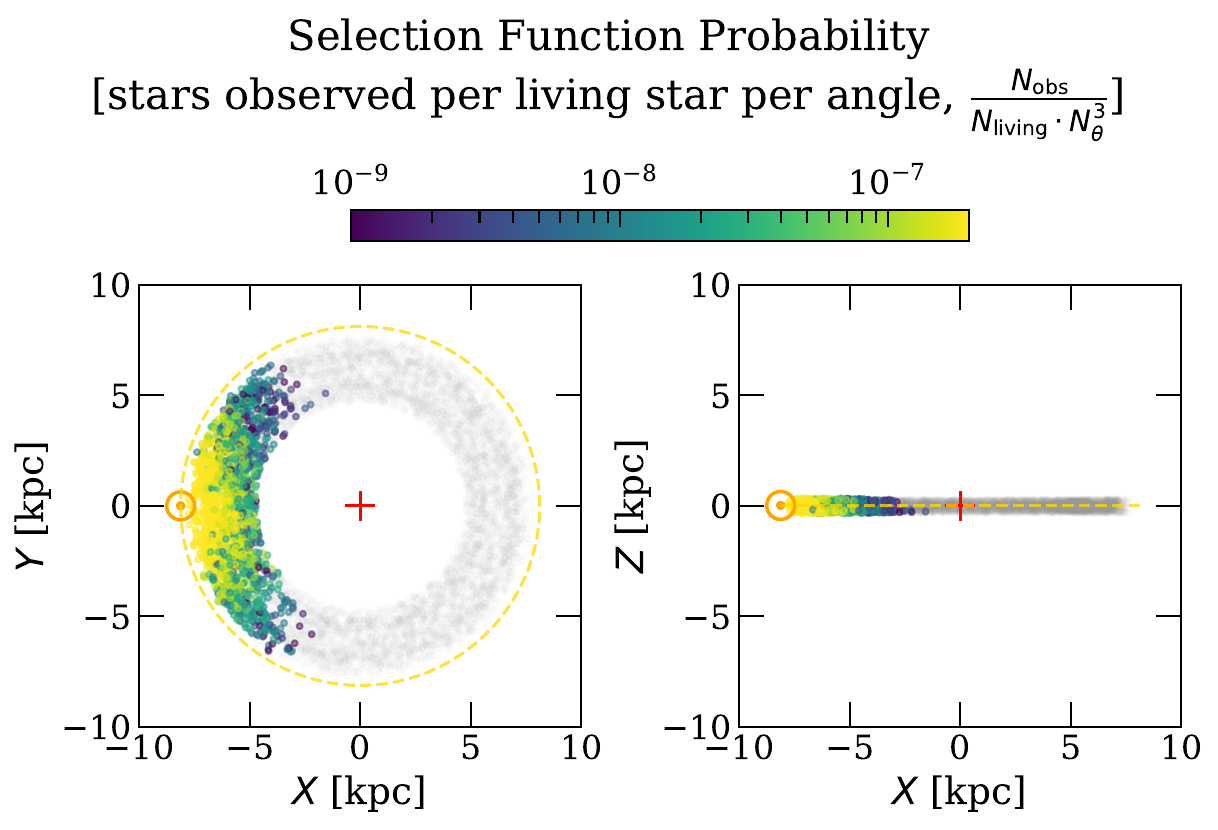}
    \includegraphics[width=0.9\textwidth]{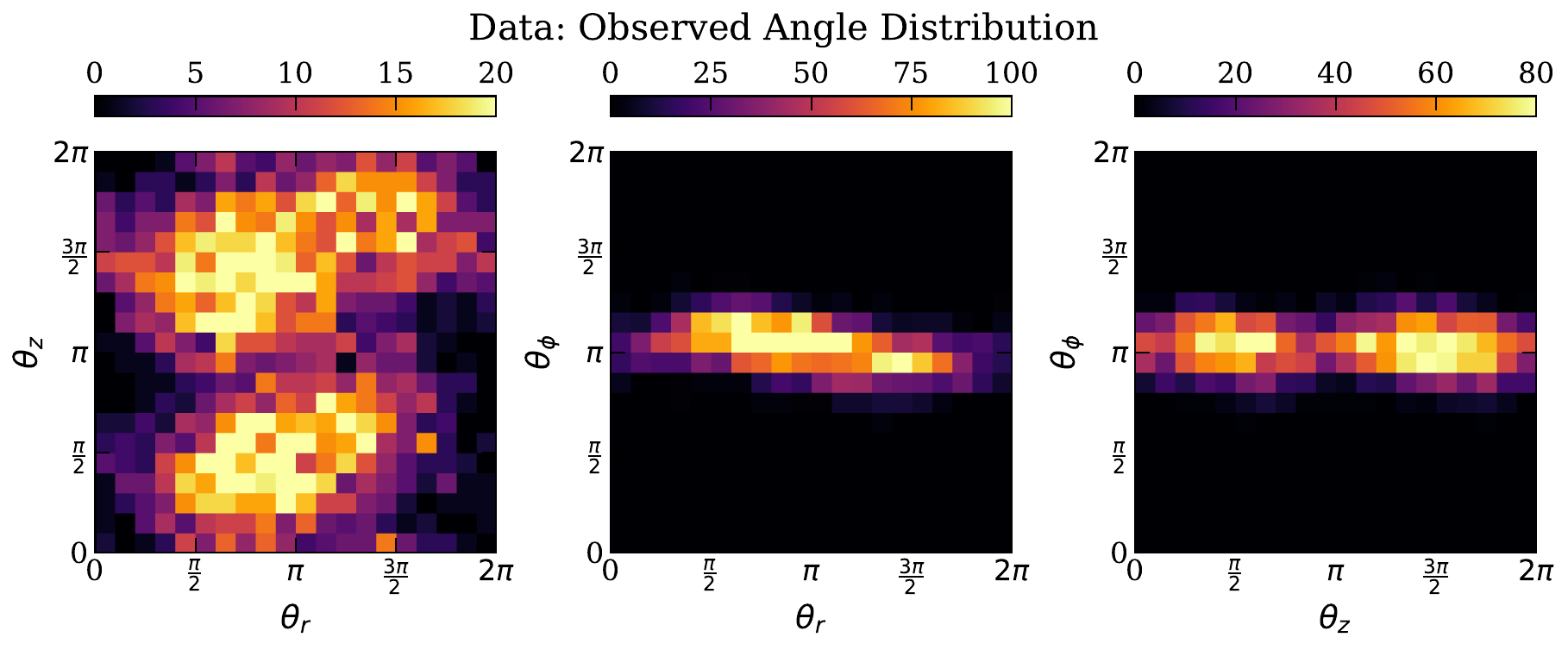}
    \includegraphics[width=0.9\textwidth]{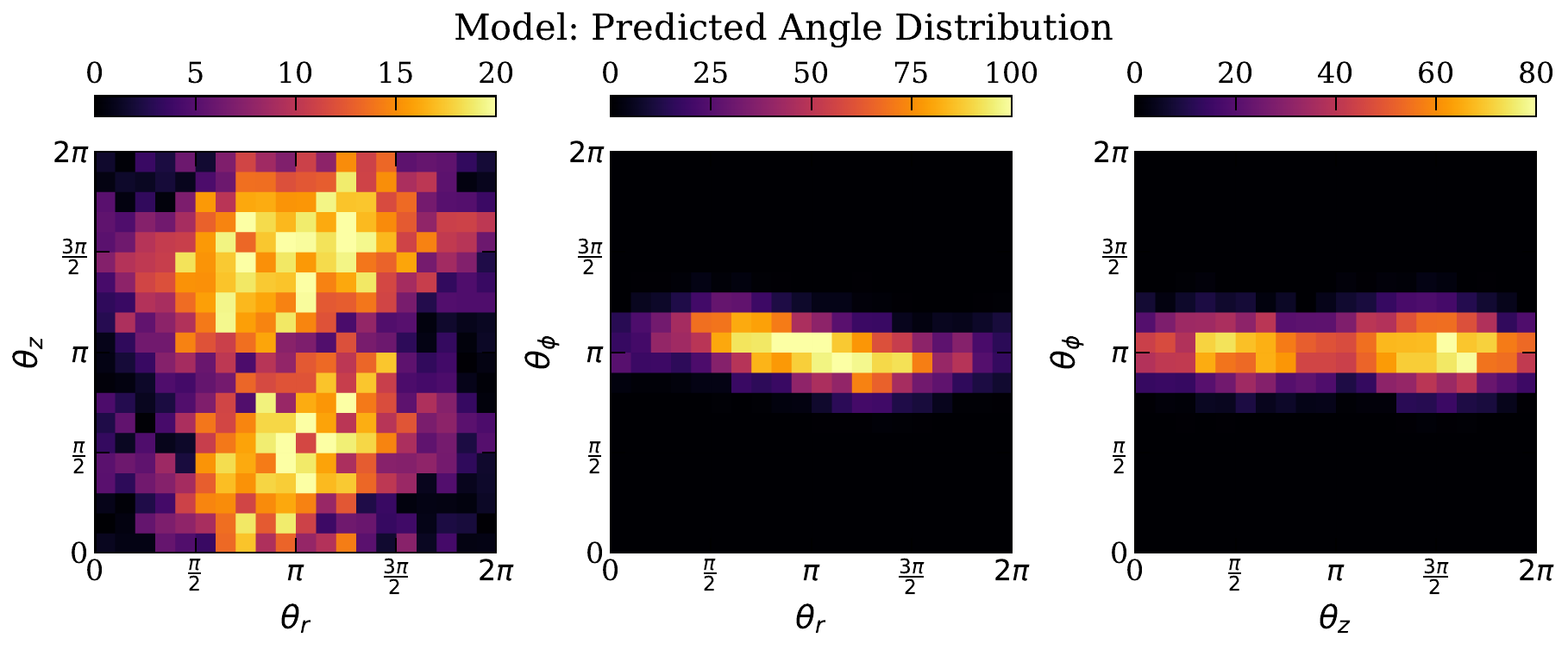}
    \caption{Illustration of our method for a representative action-metallicity patch: $\vec{J} = (30.25, 2.25, -1375)$ kpc km s$^{-1}$, $\mh = 0.05, \afe =$ low-$\alpha$. \textit{Top panel:} The selection function evaluated along the orbit, showing which orbital phases are observable and which orbital phases are not (grey points). The red symbol denotes the location of the Galactic center. The yellow symbol denotes the location of the Sun and the solar orbit (approximated as circular), showing how stars closer to the Sun are more likely to be observed. \textit{Middle panel:} The observed distribution of orbital angles for stars in this action-metallicity patch. \textit{Lower panel:} The predicted angle distribution from our model, scaled to match the observed counts.}
    \label{fig:5_fitting}
\end{figure*}

Figure~\ref{fig:5_fitting} illustrates the procedure described above for a representative action-metallicity patch. The top panel shows the selection function evaluated across the orbit, and the middle and bottom panels compare the observed and predicted angle distributions. We highlight the similarity in the shapes of the observed and predicted angle distributions. We also note that the stellar mass inferred for each action-metallicity patch is fit independently; it only depends on the ratio of observed to predicted counts for each patch.

\subsubsection{Uncertainties}\label{sssec:uncertainty}

We explicitly track three sources of uncertainty in our model. First, the statistical uncertainty on $\mathcal{N}_\star$ scales approximately as $N_\mathrm{obs}^{-1/2}$, where $N_\mathrm{obs}$ is the number of observed stars in the action-metallicity patch. For patches with few observed stars, this uncertainty dominates. Second, we estimate the Monte Carlo noise of the model sum by tracking the noise from the scatter among neighboring angle cells. Finally, there is an inherent spread in the empirical age-metallicity relation we measure (see Appendix \ref{app:ages}). To account for this, we rerun our model using the best fit age-metallicity relation for the 16th and 84th percentiles of our empirical sample to estimate the systematic uncertainty in the stellar population of each bin. 

We also account for the systematic uncertainty of incomplete orbital coverage in the inner regions by comparing our direct measurements with extrapolated exponential fits. Quoted uncertainties include the Poisson uncertainty, age systematic uncertainty, and the one-sided inner-extrapolation uncertainty (which applies to our total mass, half-mass radius, and vertical half-mass radius measurements; see \S\ref{ssec:profiles} for further discussion).

Other systematic uncertainties arise from several other sources, such as the adopted gravitational potential (which affects the transformation to action-angle coordinates), the assumed IMF (which affects the conversion from stellar counts to stellar mass), distance measurement uncertainties, and the overall complexity of the total selection function (such as the 3D dust maps). We discuss the sensitivity to these choices in \S\ref{ssec:limitations} and Appendices \ref{app:dust_imf} and \ref{app:potential}.

\section{Results}\label{sec:results}

\begin{figure*}[ht!]
    \centering
    \includegraphics[width=\textwidth]{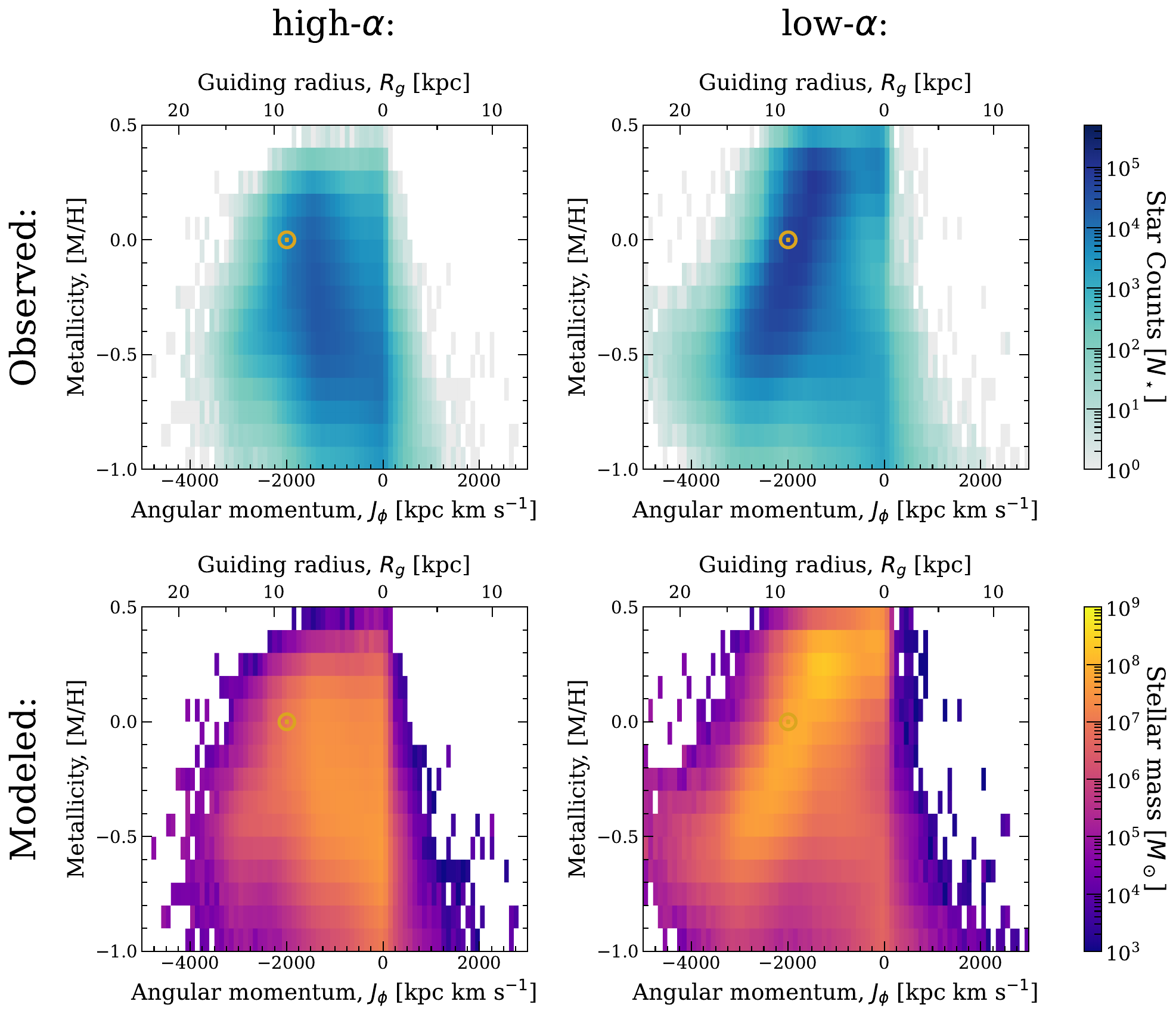}
    \caption{Observed ({\it top panels}) and mass-weighted ({\it bottom panels}) distribution of angular momentum and metallicity for the high-$\alpha$ ({\it left panels}) and low-$\alpha$ ({\it right panels}) stellar populations. The unseen action dimensions (\Jr{} and \Jz{}) are marginalized over. Patches that contain zero stars in our stellar sample cannot contain mass in our model; our MCOD should thus be interpreted as the stellar mass on orbits observable by our stellar sample (see \S\ref{ssec:profiles} and \ref{ssec:limitations} for further discussion).}
    \label{fig:6_mh_jphi}
\end{figure*}

\begin{deluxetable}{l c c c}
\tablewidth{\columnwidth}
\tabletypesize{\footnotesize}
\tablecaption{Global Properties of the Milky Way.\label{tab:mw_props}}
\tablehead{\colhead{Measurement} & \colhead{Value} & \colhead{Units}}
\startdata
$M_{\rm init}^{\rm tot}$              &  \mtotinit     &  $M_{\odot}$\tablenotemark{a} \\
$M_{\rm remnant}^{\rm tot}$           &  \mtotrem      &  $M_{\odot}$\tablenotemark{a}  \\
$M_\star^{\rm tot}$                   &  \mtot         &  $M_{\odot}$\tablenotemark{a}  \\
\hline
$M_\star^{\rm lo\alpha}$              &  \mloa         &  $M_{\odot}$\tablenotemark{a}  \\
$M_\star^{\rm hi\alpha}$              &  \mhia         &  $M_{\odot}$\tablenotemark{a}  \\
$M_\star^{\rm hi\alpha} / M_\star^{\rm lo\alpha}$      &  \hlratio  &     --        \\
\hline
$\langle\mh\rangle_{\rm tot}$         &   \mhtot   &   --    \\
$r_{\rm 1/2}$                         &  \rhalf    &    kpc    \\
\hline
$\Sigma_{\rm tot}(R = R_\odot)$       & \ssigmatot &    $M_\odot$ pc$^{-2}$  \\
$\Sigma_{\rm lo\alpha}(R = R_\odot)$  & \ssigmaloa &    $M_\odot$ pc$^{-2}$  \\
$\Sigma_{\rm hi\alpha}(R = R_\odot)$  & \ssigmahia &    $M_\odot$ pc$^{-2}$  \\
\hline
\enddata
\tablecomments{List of the inferred global properties of the Milky Way from this work.}
\tablenotetext{a}{Upper bound uncertainties are inflated using the difference between the extrapolated exponential and direct fit to account for missing mass in the inner regions (\S\ref{ssec:profiles}).}
\end{deluxetable}

Applying the methodology described in \S\ref{sec:methods}, we infer the stellar mass associated with each five-dimensional action-metallicity patch, $M_\star(\vec{J}, \mh, \afe)$. For each action-metallicity patch, we measure three different quantities (see \S\ref{ssec:inference}, \#\ref{implementation:masses}): the stellar mass formed in the Milky Way ($M_{\rm init}$), the mass currently in stellar remnants ($M_{\rm remnant}$), and the living stellar mass in the Milky Way at present-day ($M_\star$). Unless specified otherwise, every stellar mass-weighted quantity reported is a {\it present-day living} stellar mass, i.e., the IMF-weighted mass of stars still on the isochrone, with no contribution from stellar remnants (white dwarfs, neutron stars, black holes, etc.). 

The ensemble of these stellar mass-weighted action-metallicity patches form the Milky Way's MCOD, \MCOD{} (see Figure \ref{fig:6_mh_jphi} and Table \ref{tab:mw_props}). From this MCOD, we measure the Milky Way's metallicity distribution function and angular momentum distribution (\S\ref{ssec:met_jphi}). We then construct the spatial distribution of the Milky Way (\S\ref{ssec:spatial}) which we use to determine the radial and vertical profiles of the Milky Way (\S\ref{ssec:profiles}). Finally, we discuss the global integrated quantities for the Milky Way (\S\ref{ssec:integrated_mw}) and use these to place the Milky Way in the context of the local galaxy population (\S\ref{ssec:mw_context}).

\subsection{Metallicity and Angular Momentum Distributions}\label{ssec:met_jphi}

The joint distribution of angular momentum ($J_\phi$; marginalizing over the radial and vertical actions, $J_r$ and $J_z$) and metallicity is presented in Figure \ref{fig:6_mh_jphi} for both the observed counts of our stellar sample and the inferred stellar mass from our modeling. The mass-weighted model differs systematically from the observed number density in that the model upweights both the super-solar and low-metallicity regimes, reflecting the selection function corrections applied. For the low-$\alpha$ population, the negative metallicity gradient with angular momentum already visible in the data is steeper in our mass-weighted construction, suggesting that the outer disk contains a larger fraction of metal-poor stellar mass than observed. Table \ref{tab:mw_chemodyn} lists the chemical and dynamical properties measured from our inferred MCOD for the Milky Way, \MCOD.

    \begin{figure}[ht!]
    \centering
    \includegraphics[width = \columnwidth]{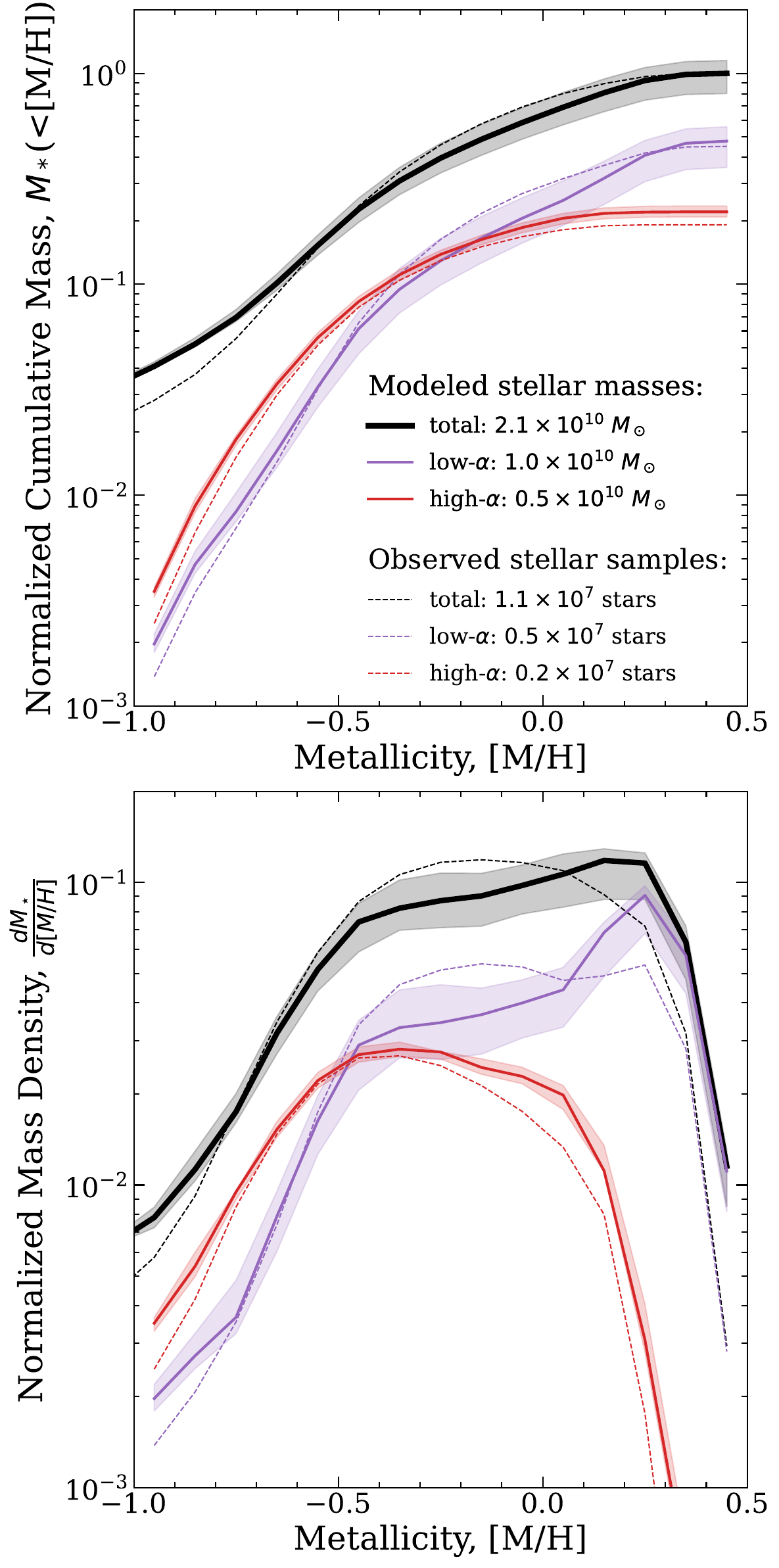}
    \caption{Normalized cumulative ({\it upper panel}) and mass density ({\it lower panel}) metallicity distributions. The stellar mass-weighted modeled distribution is shown as solid lines and normalized to the total stellar mass while the stellar number density distribution of the data is shown as dashed lines and normalized to the total number of stars in our observed sample. The black represents the total sample, while the contributions from the low- and high-$\alpha$ populations are plotted in purple and red, respectively. Note that the total stellar mass is larger than the sum of the low- and high-$\alpha$ components due to the way we chemically define the two components (see Figure \ref{fig:1_data}, lower panel).}
    \label{fig:7_cmdf}
\end{figure}

The normalized cumulative and differential metallicity distribution functions (MDFs) are shown in Figure~\ref{fig:7_cmdf}. We measure the mean metallicity of the Galaxy to be \mhtot{} and the average metallicities of the low- and high-$\alpha$ disks to be \mhloa{} and \mhhia{}, respectively. Uncertainties for these values are dominated by the metallicity bin width. Relative to the observed distributions, the mass-weighted model is shifted towards super-solar metallicities, mainly due to upweighting inner disk orbits that are only visible at a few orbital phases. As expected, the low-$\alpha$ population is more metal-rich, peaking above solar values, than the high-$\alpha$ population, which dominates the total mass budget at low metallicities.

\begin{figure}[ht!]
    \centering
    \includegraphics[width = \columnwidth]{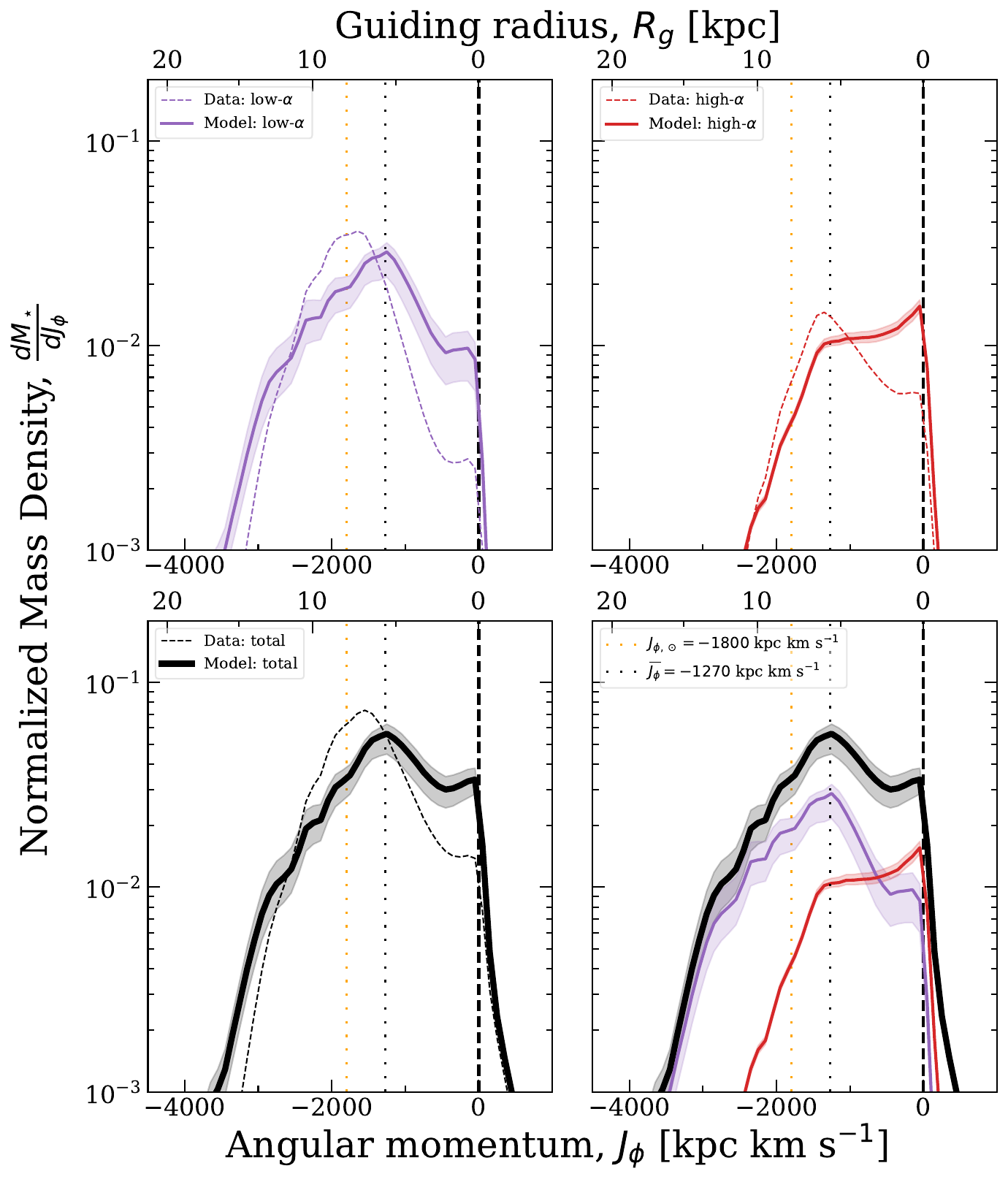}
    \caption{Normalized mass density angular momentum distribution. The stellar mass-weighted modeled distribution is shown as solid lines and normalized to the total measured stellar mass while the stellar number density distribution of the observed data is shown as dashed lines and normalized to the total number of stars in our observed sample. The black represents the complete stellar population, while the contributions from the low- and high-$\alpha$ components are plotted in purple and red, respectively. We measure the mass-weighted angular momentum of the Milky Way to be $\overline{J_\phi} = \JphiMW \, \mathrm{kpc\,km\,s^{-1}}$, consistent with a disk-dominated galaxy.}
    \label{fig:8_jphi}
\end{figure}

Figure~\ref{fig:8_jphi} shows the distribution of stellar mass with angular momentum. We measure a global mass-weighted mean angular momentum of $\overline{J_\phi} = \JphiMW \, \mathrm{kpc\,km\,s^{-1}}$. Relative to the observed stellar counts, the mass-weighted construction enhances the density of stars at angular momenta well above and well below the solar value. This concentrates the high-$\alpha$ population at lower $J_\phi$, consistent with the kinematically hotter, thicker component. The low-$\alpha$ population dominates at larger $J_\phi$, corresponding to rotationally-supported, near-circular orbits characteristic of the thin disk. We observe the presence of low-amplitude bumps in the $J_\phi$ distribution resembling features already present in {\it Gaia} mappings of the disk \citep[e.g.,][]{Antoja2018}, which have been attributed to transient spiral arms \citep{Hunt2018} and resonant trappings from the bar \citep{Chiba2021}.

From dynamical cuts in orbital circularity, we find the Milky Way to be a disk-dominated galaxy with $\sim76\%$ of stars on cold orbits ($\eta > 0.8$) and $\sim18\%$ of stars on warm orbits ($0.2 < \eta < 0.8$). We find few stars ($\sim4\%$) to be in the hot inner bulge and stellar halo ($|\eta| < 0.2$), although this is likely affected by orbit incompleteness in our stellar sample. Very few stars ($\sim1-2\%$) are on retrograde orbits ($\eta < -0.2$), providing evidence against a substantial counter-rotating disk.

\begin{deluxetable}{l c c c}
\tablewidth{\columnwidth}
\tabletypesize{\footnotesize}
\tablecaption{Chemical and Dynamical Properties of the Milky Way.\label{tab:mw_chemodyn}}
\tablehead{\colhead{Measurement} & \colhead{Value} & \colhead{Units}}
\startdata
$\langle\mh\rangle_{\rm tot}$         &   \mhtot   &   --\tablenotemark{a}    \\
$\langle\mh\rangle_{\rm lo\alpha}$    &   \mhloa   &   --\tablenotemark{a}    \\
$\langle\mh\rangle_{\rm hi\alpha}$    &   \mhhia   &   --\tablenotemark{a}    \\
\hline
$d\langle\mh\rangle_{\rm tot}/dR$     &   \mhgradtot  &  dex/kpc  \\
$d\langle\mh\rangle_{\rm lo\alpha}/dR$     &   \mhgradloa  &  dex/kpc  \\
$d\langle\mh\rangle_{\rm hi\alpha}/dR$     &   \mhgradhia  &  dex/kpc  \\
\hline
$\langle L_z \rangle$                  &  \JphiMW   &    kpc km s$^{-1}$\tablenotemark{a}   \\
$f_{\rm cold}$ ($\eta > 0.8)$         &  \fcold    &    --\tablenotemark{b} \\
$f_{\rm warm}$ ($0.2 < \eta < 0.8)$   &  \fwarm    &    --\tablenotemark{b} \\
$f_{\rm hot}$ ($|\eta| < 0.2)$        &  \fhot     &    --\tablenotemark{b} \\
$f_{\rm counter}$ ($\eta < -0.2)$     &  \fcrot    &    --\tablenotemark{b} \\
\hline
\enddata
\tablecomments{List of the inferred chemical and dynamical properties of the Milky Way from this work.}
\tablenotetext{a}{Uncertainties are dominated by the binning width.}
\tablenotetext{b}{Circularity cuts for the cold, warm, hot, and counter-rotating components taken from \citet{Zhu2022}.}
\end{deluxetable}

\subsection{Spatial Reconstruction}\label{ssec:spatial}

To spatially visualize the Galaxy implied by our inferred MCOD, we transform our results from orbital action-space back to phase-space coordinates using torus mapping (see \S\ref{ssec:actionangle}). Following our assumption of uniform-angle distribution, the stellar mass of each action-metallicity patch is spread uniformly across all torus-mapped points, producing a three-dimensional, selection function-corrected construction of the stellar mass distribution of the Milky Way.

\begin{figure}[ht!]
    \centering
    \includegraphics[width = \columnwidth]{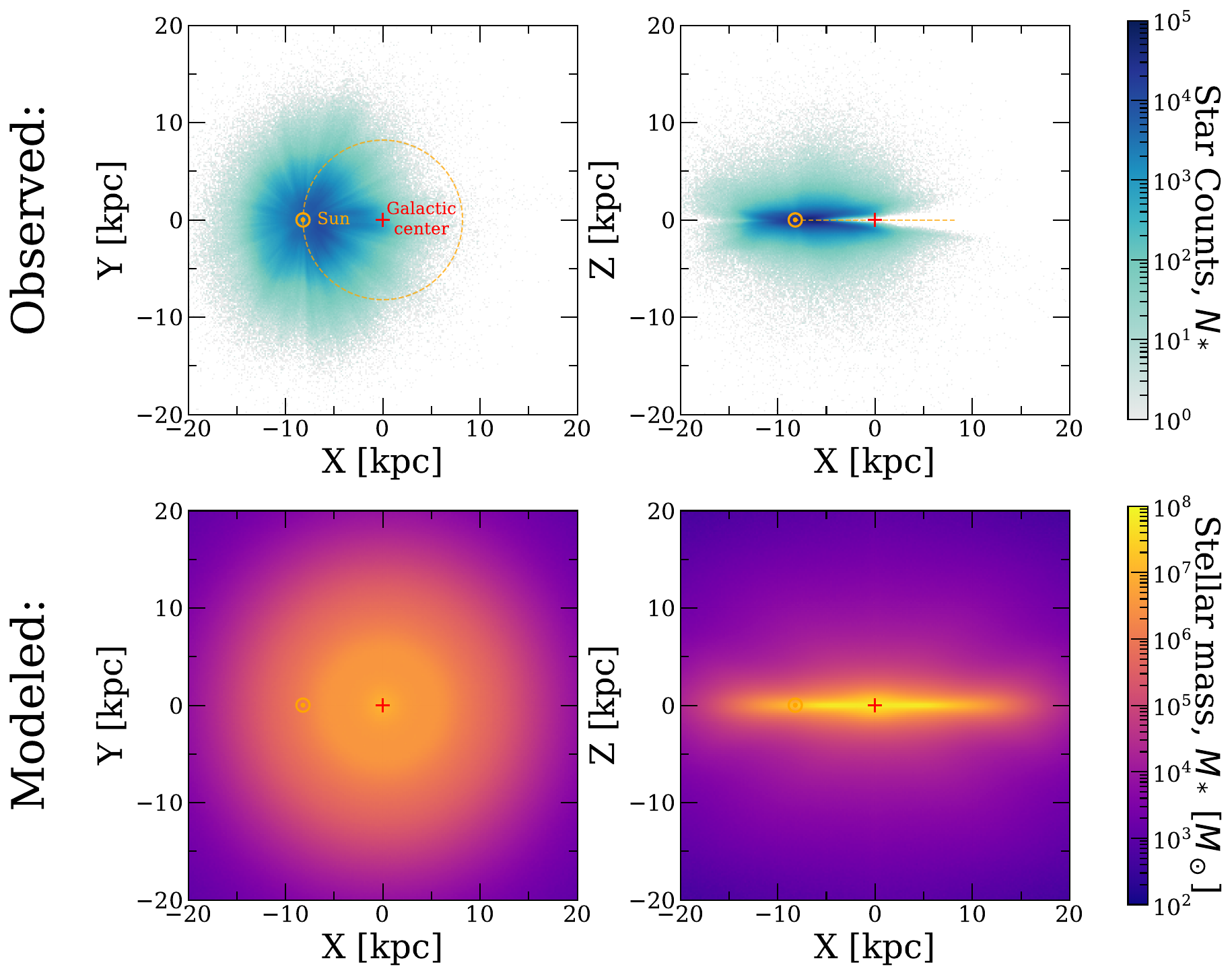}
    \caption{Comparison of the spatial distribution of our observed {\it Gaia} DR3 giant sample ({\it top panel}) to our selection-function corrected, modeled Milky Way ({\it bottom panel}). Our modeled Milky Way is axisymmetric by construction.}
    \label{fig:9_spatial_comp}
\end{figure}

Figure~\ref{fig:9_spatial_comp} compares the observed spatial distribution of our sample to the reconstructed model. The observed data exhibit strong selection effects including a pronounced underdensity of stars along the Galactic midplane due to dust extinction and an exponential decline in stellar counts with heliocentric distance due to magnitude limits. Our reconstructed Galaxy fills in these regions to produce a smooth, extended distribution. The exception is the inner Galaxy, where the reconstruction shows an under-density within a few kiloparsecs of the center (see Figure \ref{fig:9_spatial_comp}, bottom left panel). Orbits in this region are hidden at every orbital phase due to interstellar dust on the midplane, so they contain no observed stars and are assigned no mass. This is an inherent limitation of an optical survey; {\it Gaia} XP\,$\times$\,RVS simply cannot see through the dust to the inner regions of the Milky Way, and we quantify the missing mass in \S\ref{ssec:integrated_mw}.

\begin{figure*}[ht!]
    \centering
    \includegraphics[width = \textwidth, trim=0cm 0cm 0cm 0cm]{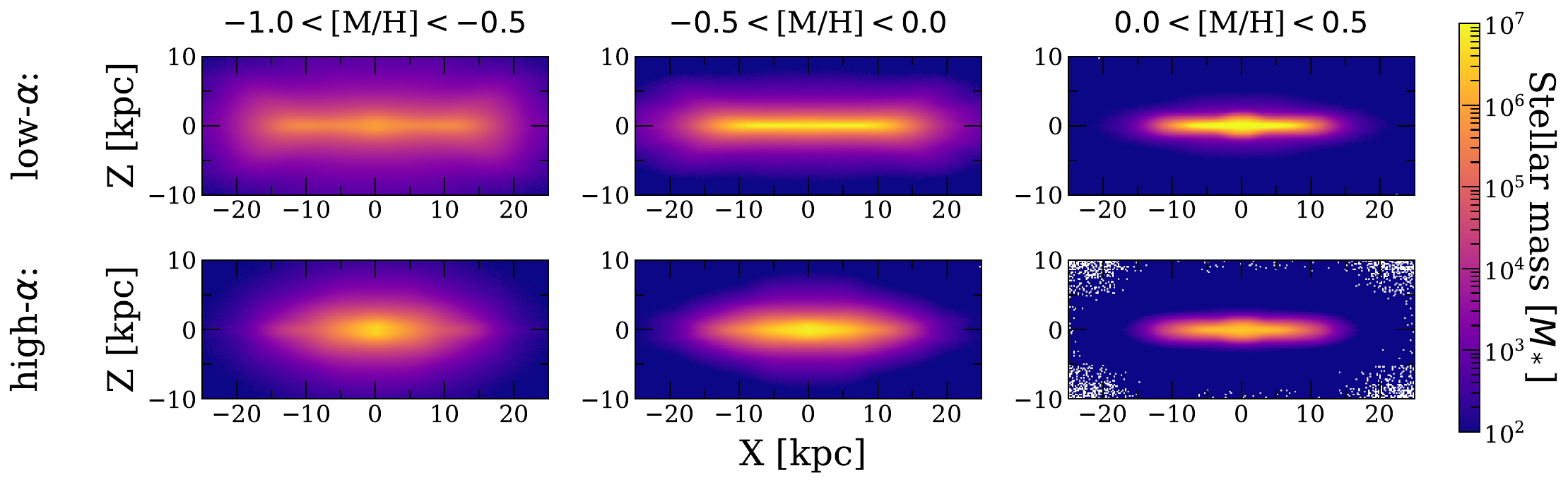}
    \caption{The edge-on spatial distribution of our reconstructed Milky Way for various bulk metallicity bins ({\it columns}), separated into the low- and high-$\alpha$ populations ({\it rows}). For each population, the radial extent decreases with increasing metallicity. The vertical flaring of the disk is visible in the low-$\alpha$ disk.}
    \label{fig:10_spatial_met}
\end{figure*}

The edge-on structure of the Galaxy as a function of metallicity and $\alpha$-abundance is shown in Figure~\ref{fig:10_spatial_met}. The high-$\alpha$ population forms a geometrically thick, centrally-concentrated component consistent with the classical thick disk. By contrast, the low-$\alpha$ population is confined to a thin, radially extended disk whose scale length shrinks with increasing metallicity. Within each population, the vertical thickness grows with radius. We will quantify these two trends in the next section, often taken to be signatures of the inside-out and upside-down evolution of the Galactic disk \citep[e.g.,][]{Bovy2012a,Bird2013,Xiang2022}.

\subsection{Radial and Vertical Structure}\label{ssec:profiles}

\begin{figure*}[ht!]
    \centering
    \includegraphics[width = \textwidth]{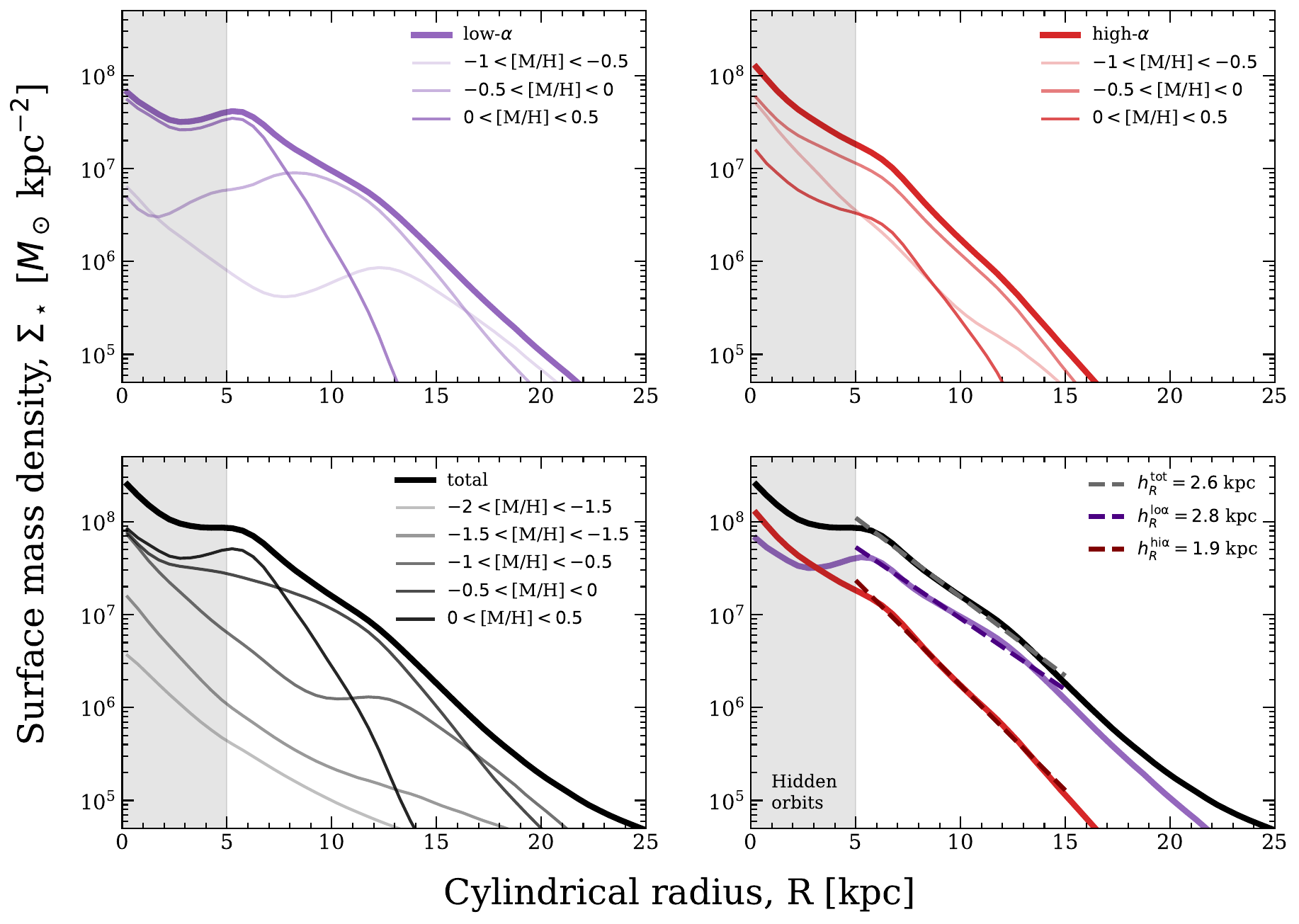}
    \caption{Surface mass density as a function of cylindrical radius for the total ({\it black}), low-$\alpha$ ({\it purple}), and high-$\alpha$ ({\it red}) populations for different metallicity cuts. The scale length of each component is calculated by fitting an exponential profile to the surface mass density profile between $5 \leq R \leq 15$ kpc, and the corresponding best-fit profiles are over-plotted in the lower right panel. The low-$\alpha$ disk is more extended than the high-$\alpha$ disk, and the metallicity gradient of the low-$\alpha$ disk is visible in the upper left panel.}
    \label{fig:11_scale_length}
\end{figure*}

\begin{deluxetable}{l c c c}
\tablewidth{\columnwidth}
\tabletypesize{\footnotesize}
\tablecaption{Structural Properties of the Milky Way.\label{tab:mw_struc}}
\tablehead{\colhead{Measurement} & \colhead{Value} & \colhead{Units}}
\startdata
$h_R^{\rm tot}$                       & \rscale    &    kpc\tablenotemark{a}    \\
$h_R^{\rm lo\alpha}$                  & \rscaleloa &    kpc\tablenotemark{a}    \\
$h_R^{\rm hi\alpha}$                  & \rscalehia &    kpc\tablenotemark{a}    \\
\hline
$r_{1/2}^{\rm tot}$                   & \rhalf     &    kpc\tablenotemark{b}    \\
$r_{1/2}^{\rm lo\alpha}$              & \rhalfloa  &    kpc\tablenotemark{b}    \\
$r_{1/2}^{\rm hi\alpha}$              & \rhalfhia  &    kpc\tablenotemark{b}    \\
\hline
$z_{1/2}^{\rm tot}$                   & \zhalf     &    kpc\tablenotemark{c}       \\
$z_{1/2}^{\rm lo\alpha}$              & \zhalfloa  &    kpc\tablenotemark{c}       \\
$z_{1/2}^{\rm hi\alpha}$              & \zhalfhia  &    kpc\tablenotemark{c}       \\
\hline
\enddata
\tablecomments{List of the inferred structural properties of the Milky Way from this work.}
\tablenotetext{a}{Determined by fitting the radial surface mass density profiles $5 \leq R \leq 15$ kpc to an exponential profile.}
\tablenotetext{b}{Lower bound uncertainties are inflated using the difference between the extrapolated exponential and direct fit to account for missing mass in the inner regions (\S\ref{ssec:profiles}).}
\tablenotetext{c}{Lower bound uncertainties are inflated by extrapolating the inner profiles to be constant $z_{1/2}$ to account for missing mass in the inner regions (\S\ref{ssec:profiles}).}
\end{deluxetable}

Figure \ref{fig:11_scale_length} shows the constructed radial surface mass density profiles. We fit the range $5 \leq R \leq 15$ kpc to an exponential profile to determine scale lengths. We measure $h_R^{\rm tot} = \rscale$ kpc for the Galaxy, $h_R^{\rm lo\alpha} = \rscaleloa$ kpc for the low-$\alpha$ population, and $h_R^{\rm hi\alpha} = \rscalehia$ kpc for the high-$\alpha$ population. This corresponds to a local surface density of $\Sigma_\star(R_\odot) = \ssigmatot \, M_\odot \, {\rm pc}^{-2}$, with a $\ssigmahia \, M_\odot \, {\rm pc}^{-2}$ contribution from the high-$\alpha$ disk and a $\ssigmaloa \, M_\odot \, {\rm pc}^{-2}$ contribution from the low-$\alpha$ disk.

We determine the half-mass radius directly from our reconstruction as the cylindrical radius enclosing half the living stellar mass, measuring $r_{1/2,\,{\rm dir}}^{\rm tot} = \rhalfdirect$~kpc. Given the flattening of the inner regions due to orbital incompleteness, we also compute the half-mass radius by extrapolating the best-fit exponential profile inward, $r_{\rm 1/2, \, ext}^{\rm tot} = 1.678\,h_R = \rhalfexp$ kpc. We take the direct measurement as our central value and add the difference between the direct and extrapolated measurements in quadrature to its lower uncertainty, yielding $r_{\rm 1/2}^{\rm tot} = \rhalf$ kpc. Performing the same procedure for the low- and high-$\alpha$ disk yields measurements of $r_{1/2}^{\rm lo\alpha} = \rhalfloa$~kpc and $r_{1/2}^{\rm hi\alpha} = \rhalfhia$ kpc. In \S\ref{ssec:integrated_mw}, we perform a similar correction on the Milky Way's integrated stellar masses derived from this work.

As expected, the low-$\alpha$ disk is more radially extended than the high-$\alpha$ disk \citep[e.g.,][]{Bovy2012a}. Slicing the low-$\alpha$ profile by metallicity, the radial metallicity gradient of the low-$\alpha$ disk is visible (see Figure \ref{fig:11_scale_length}, upper left panel). The most metal-rich stars are concentrated in the inner Galaxy and form concentric rings whose peaks increase in radius with decreasing metallicity. This is the same ``donut''-shaped mono-abundance structure reported by \citet{BovyRix2016}, \citet{Imig2025}, and \citet{Lian2025} and is consistent with an inside-out formation picture of the disk.

\begin{figure}[ht!]
    \centering
    \includegraphics[width = \columnwidth]{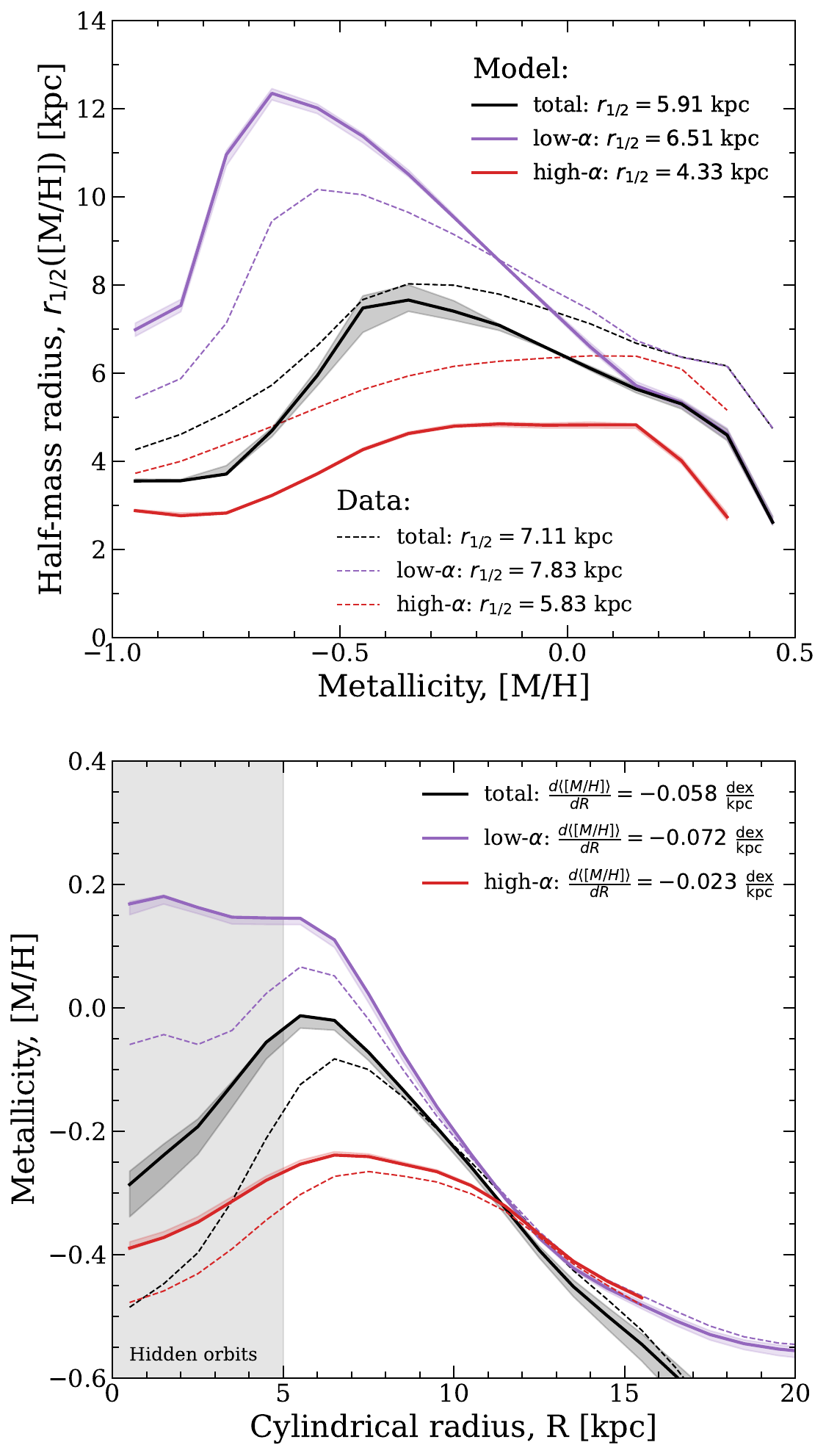}
    \caption{Radial metallicity profile. The half-mass radius as a function of metallicity bin ({\it upper panel}) and average metallicity as a function of cylindrical radius ({\it lower panel}). The black represents the total sample, while the contributions from the low-$\alpha$ and high-$\alpha$ populations are plotted in purple and red, respectively. The stellar mass-weighted modeled distribution is shown as solid lines while our observed stellar sample is shown as dashed lines. We measure the global half-mass radius of the Galaxy to be $r_{1/2} = \rhalf$ kpc and the total metallicity gradient to be $d\langle\mh\rangle/dR_{\rm tot} = \mhgradtot$ dex/kpc.}
    \label{fig:12_halfmass}
\end{figure}

The upper panel of Figure~\ref{fig:12_halfmass} shows the dependence of half-mass radius on metallicity. The high-$\alpha$ population shows a weak, positive correlation between half-mass radius and metallicity while the low-$\alpha$ population shows a strong, linear anticorrelation. Both of these phenomena are consistent with inside-out disk formation. In the high-$\alpha$ disk, the disk was still growing and enriching and stellar metallicity serves as a proxy for age \citep[see Appendix \ref{app:ages},][]{Xiang2022}. Old, metal-poor high-$\alpha$ stars formed when the disk was small and are more centrally located while younger, metal-rich high-$\alpha$ stars formed after the disk had grown and are more radially extended. This creates the positive trend between half-mass radius and metallicity seen in the top panel of Figure \ref{fig:12_halfmass}. Conversely, during the low-$\alpha$ disk phase, the inner disk is more metal-rich because it began forming stars earlier and more efficiently, while the outer disk formed later and is more diluted. As a result, metal-rich low-$\alpha$ stars are more centrally concentrated while the metal-poor low-$\alpha$ stars are more extended. Below $\mh \lesssim -0.8$, the low-$\alpha$ profile seems to turn over, although we note that this is where the sample size becomes small and the differentiation between the two disks becomes difficult to discern (see Figure \ref{fig:1_data}, lower panel).

We measure a metallicity gradient of $\mhgradtot$ dex/kpc for the Galaxy based on the profile within $5 \leq R \leq 15$ kpc. This is driven by a steep metallicity gradient of $\mhgradloa$ dex/kpc for the low-$\alpha$ disk and a shallow metallicity gradient of $\mhgradhia$ dex/kpc for the high-$\alpha$ disk (see Figure \ref{fig:12_halfmass}, lower panel). The data preferentially suppress metal-rich stars in the dust-obscured inner disk and metal-poor stars at large radii, contributing to the steeper metallicity gradient in our reconstruction.

\begin{figure*}[ht!]
    \centering
    \includegraphics[width = \textwidth]{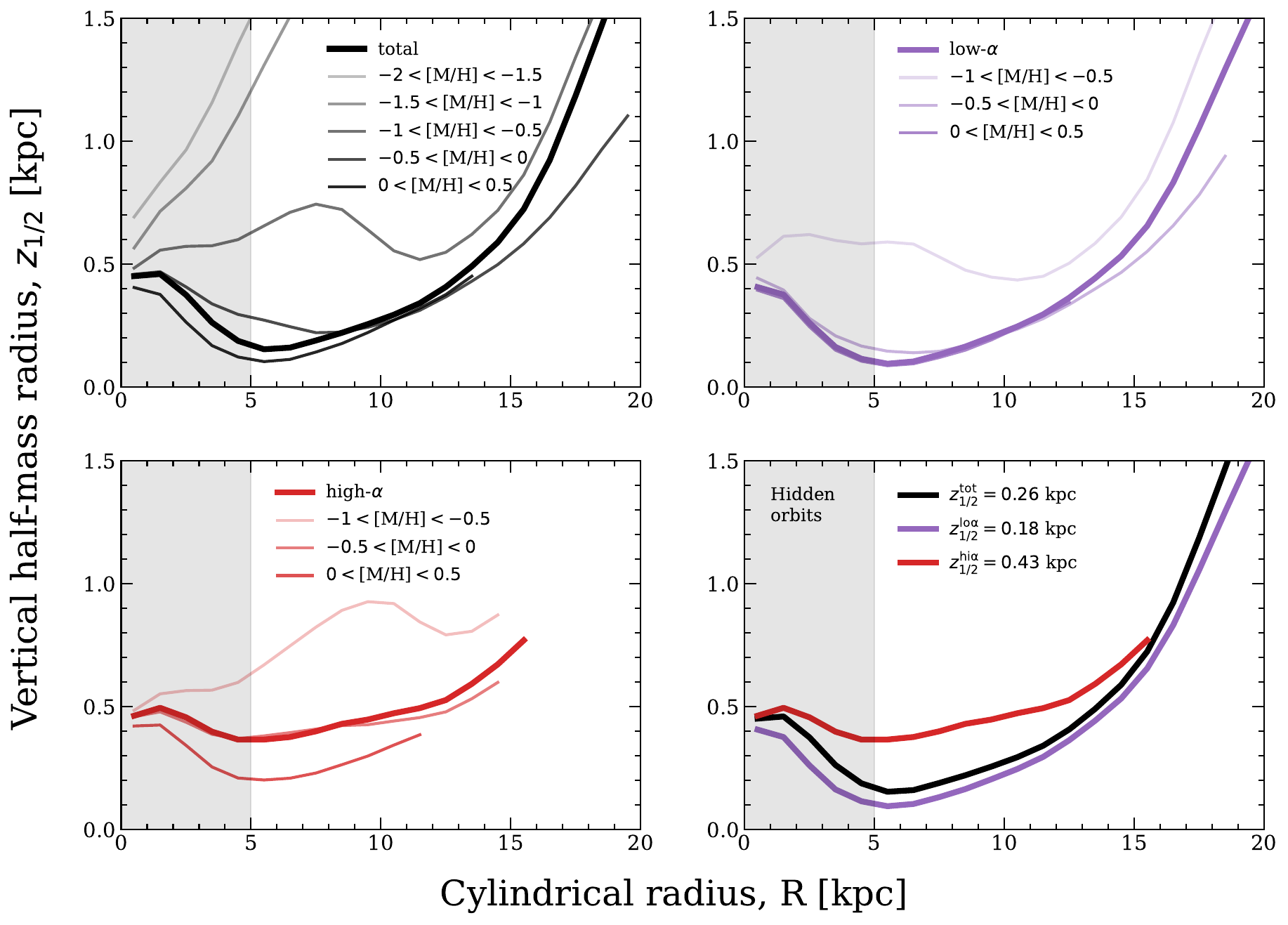}
    \caption{Vertical half-mass radius as a function of radius for the total ({\it black}), low-$\alpha$ ({\it purple}), and high-$\alpha$ ({\it red}) populations for different metallicity cuts. Radial bins are only plotted if their radial surface mass density is greater than $5 \times 10^4$ \Msol{} kpc$^{-2}$. The high-$\alpha$ disk is thicker than the low-$\alpha$ disk, as expected, and the low-$\alpha$ disk flares substantially at large radii.}
    \label{fig:13_vertical}
\end{figure*}

The vertical structure of our reconstructed Milky Way is presented in Figure \ref{fig:13_vertical}. We measure the vertical half-mass radius directly as the vertical height enclosing half the living stellar mass over all radii, measuring $z_{\rm 1/2, dir}^{\rm tot} = \zhalfdirect$~kpc. We do not report scale heights because the vertical distribution is not well-fit to an exponential profile. As observed for the radial profile, the increase in $z_{\rm 1/2}$ interior to 5 kpc is likely driven by orbital incompleteness on the midplane and not a true physical feature of the Milky Way. As such, we also determine the vertical half-mass radius when keeping the vertical half-mass radius constant interior to 5 kpc. This yields a global extrapolated vertical half-mass radius of $z_{\rm 1/2, \, ext}^{\rm tot} = \zhalfexp$ kpc, and we fold this into our reported measurement in an identical fashion to the half-mass radius, yielding: $z_{\rm 1/2}^{\rm tot} = \zhalf$~kpc. 

The perhaps most striking result is the flaring of both chemically-defined populations. While the high-$\alpha$ disk shows moderate flaring, with $z_{1/2}$ starting $\sim0.5$ kpc in the inner regions and rising to $\sim0.8$ kpc in the outskirts, the low-$\alpha$ disk is much more dramatic. For these stars, $z_{1/2}$ rises steadily outward from $\sim0.1$ kpc starting around 5 kpc, reaching $\geq 1$ kpc by $R\approx18$ kpc. The flaring of the outer disk may arise from several processes: secular vertical heating, radial migration, or external perturbations from mergers. Figure \ref{fig:13_vertical} represents the clearest mass-weighted and completeness-corrected estimate that may serve to differentiate these mechanisms.

As expected, the low-$\alpha$ disk is thinner than the high-$\alpha$ disk, with vertical half-mass radii of $z_{\rm 1/2}^{\rm lo\alpha} = \zhalfloa$~kpc and $z_{\rm 1/2}^{\rm hi\alpha} = \zhalfhia$~kpc. This reflects the near-interchangeable use of the thin/low-$\alpha$ disk and thick/high-$\alpha$ disk. When slicing the high-$\alpha$ disk by metallicity, we note the clean separation in vertical structure by metallicity: the metal-poor populations have larger vertical half-mass radii than metal-rich populations. This is consistent with an upside-down picture of the Milky Way's formation, which predicts that older populations were born in a thick, dynamically hot layer with subsequent generations forming thinner, dynamically colder layers.

\subsection{The Integrated Milky Way}\label{ssec:integrated_mw}

\begin{figure}[ht!]
    \centering
    \includegraphics[width = 0.45\textwidth]{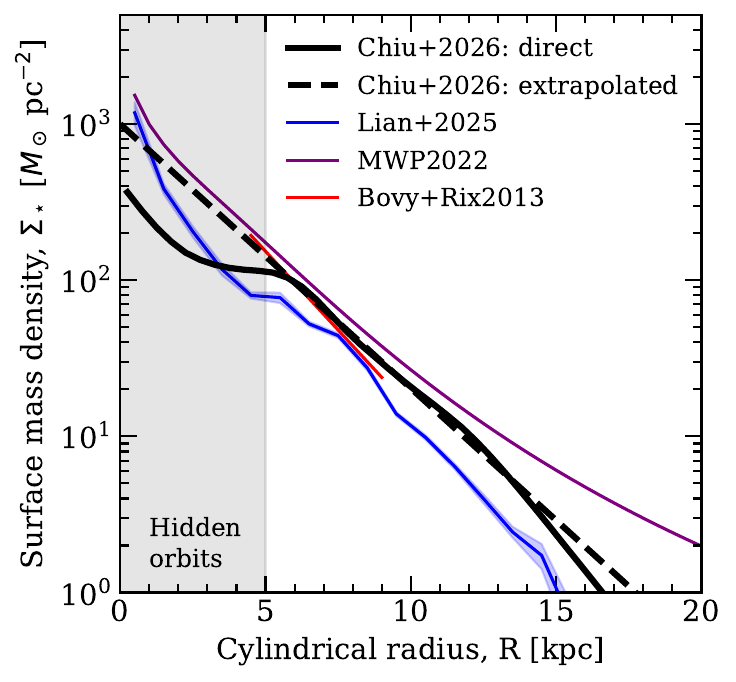}
    \caption{Comparison of the surface mass density profile of this work with other literature profiles \citep{Lian2025,gala,BovyRix2013}. From comparisons to \citet{Lian2025} and our extrapolated exponential profile, we estimate that we are missing $\sim0.5-1.3 \times 10^{10}$ \Msol{} interior to 5 kpc. This is the additional stellar mass to be gained by incorporating an infrared survey into our methodology.}
    \label{fig:14_comparison}
\end{figure}

As shown in Figures \ref{fig:11_scale_length} and \ref{fig:13_vertical} and discussed in \S\ref{ssec:profiles} and \S\ref{ssec:limitations}, we are likely missing mass in the inner, on-plane region of the Milky Way. In order to roughly quantify the amount of stellar mass we are missing in the inner regions, we compare our surface mass density profile to other measurements in the literature. In Figure \ref{fig:14_comparison}, we use our total, present-day stellar+remnant profile for direct comparison with both dynamical and density studies. We find that our profile lies between the profiles of \citet{Lian2025} and \citet{gala} and is slightly less shallow than the dynamical measurement of \citet{BovyRix2013}, but deviates substantially from all works interior to $R\sim5$ kpc. Specifically, comparing our profile with that measured from APOGEE by \citet{Lian2025}, we find that although both profiles deviate from an exponential profile in the inner regions, our inner disk reconstruction is much more shallow. The difference in mass between our reconstruction and \citet{Lian2025} for $R \lesssim 5$ kpc is $\sim0.5 \times 10^{10}$ \Msol{}. Extrapolating the disk mass from the scale length we measure for $5 \leq R \leq 15$ kpc yields a mass of $\sim4\times10^{10}$\Msol, equating to about $\sim 1.3\times 10^{10}$\Msol{} of missing mass (primarily concentrated $\lesssim 5$ kpc). Therefore, we quote $\sim0.5-1.3\times10^{10}$ \Msol{} as the additional mass future work would gain by incorporating an infrared survey. We add the difference between our extrapolated and direct mass measurements in quadrature for all stellar masses derived from this work. Looking ahead, combining {\it Gaia} DR4 with the SDSS-V Galactic Genesis is the most promising avenue for complete orbital coverage.

With this in our bookkeeping, our results imply that the Milky Way has formed a total of $M_{\rm init}^{\rm tot} = \mtotinit$ \Msol{} in stars. At present-day, $M_{\rm remnant}^{\rm tot} = \mtotrem$ \Msol{} are in stellar remnants and $M_\star^{\rm tot} = \mtot$ \Msol{} are in stars. Of the total living stellar mass, \mloa{}\Msol{} resides in the low-$\alpha$ stellar population and \mhia{}\Msol{} resides in the high-$\alpha$ stellar population. This equates to a mass ratio of \hlratio{} for the high- to low-$\alpha$ disk, indicating that the mass budget is dominated by the chemically-defined thin/low-$\alpha$ disk. The two populations do not sum to the total because of the gap between the chemically-defined low- and high-$\alpha$ populations as well as due to the cut at low metallicities where the distinction between the two is less pronounced (see Figure \ref{fig:1_data}, lower panel). This indeterminate region has a total living stellar mass of \mgap{}\Msol{}. We present the global properties of the Milky Way in Table~\ref{tab:mw_props}.

\subsection{The Milky Way in Context}\label{ssec:mw_context}

\begin{figure*}[ht!]
    \centering
    \includegraphics[width = \textwidth, trim=0cm 0cm 0cm 0cm]{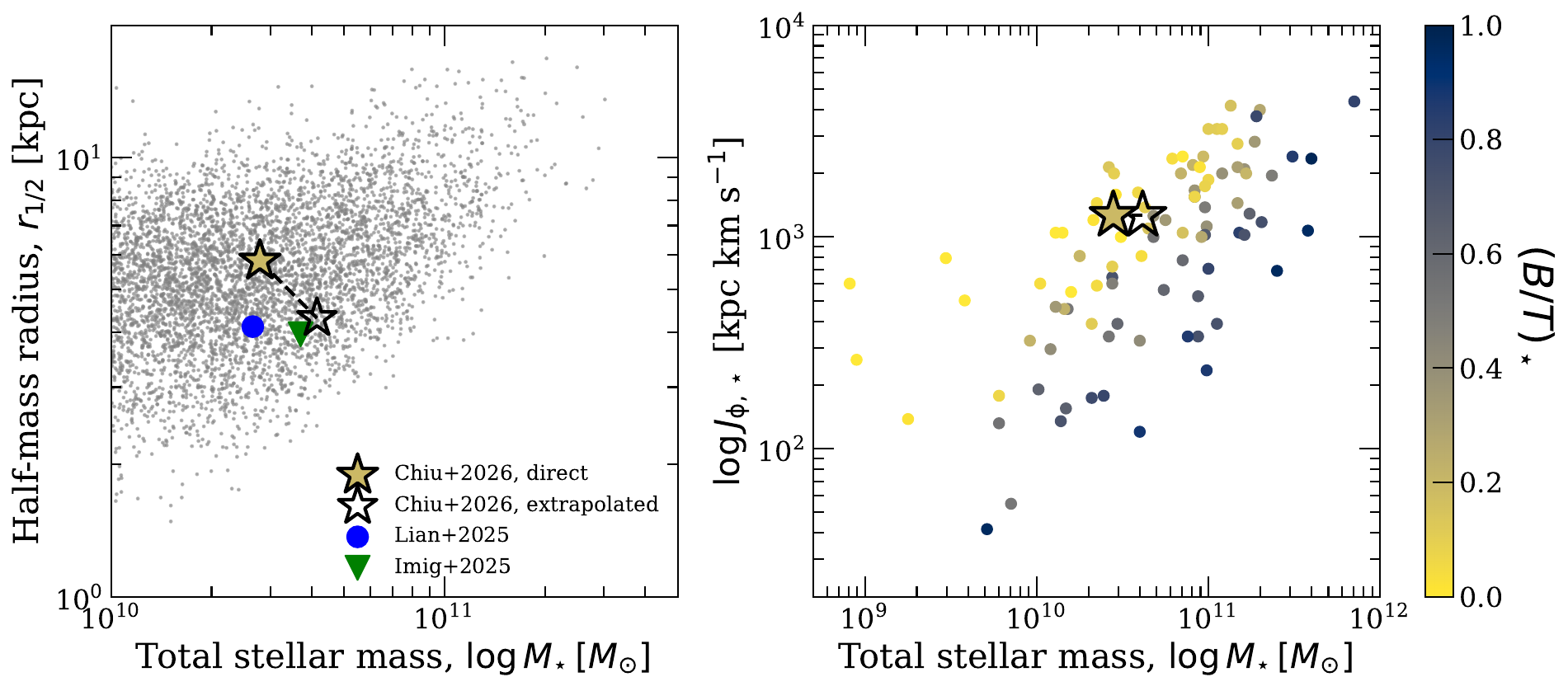}
    \caption{The properties of the Milky Way (black star; Chiu+2026) in the context of the broader external galaxy population. The shaded black star represents our direct measurement and the outlined black star represents our measurement using our extrapolated exponential profile measured for $5 \leq R \leq 15$ kpc to account for the missing mass in the inner regions (\S\ref{ssec:integrated_mw}). {\it Left panel:} Relation between half-mass radius and stellar mass. The galaxy sample of \citet{Lian2024} is in grey, and the measurements of \citet{Lian2025} and \citet{Imig2025} for the Milky Way are shown in blue and green, respectively, for comparison. Statistical uncertainties are smaller than the symbols. {\it Right panel:} Relation between angular momentum and stellar mass colored by bulge-to-total ratio. The galaxy sample of \citet{Fall2018} is plotted against our measurement for the Milky Way.}
    \label{fig:15_galaxy_comp}
\end{figure*}

Figure \ref{fig:15_galaxy_comp} places the Milky Way among external galaxies on two planes that follow directly from the MCOD. We use the living+remnant stellar mass for fair comparison. The left panel of Figure \ref{fig:15_galaxy_comp} places our measurements for the Milky Way on the size--mass plane. From our direct measurement, we find that, in accordance with \citet{Lian2024} and \citet{Lian2025}, the Milky Way is less massive than previously thought, placing it closer to the broader local galaxy population. As discussed in \S\ref{ssec:integrated_mw} and \S\ref{ssec:limitations}, the reported total stellar mass is likely underestimated due to unobservable orbits in the inner regions. As such, we also show the correction to total stellar mass and half-mass radius inferred from extrapolating our exponential fit, which pushes our measurement closer to previous work \citep[e.g.,][]{Imig2025}. Further work is needed to constrain the stellar mass density distribution of the inner Milky Way, and applying this method to upcoming infrared surveys is a promising next step.

We also place our Galaxy on the $j_\star$--$M_\star$ relation \citep{Fall2013,Fall2018}, which is shown in the right panel of Figure \ref{fig:15_galaxy_comp}. This is the first measurement from a mass-weighted sum over stellar orbits (rather than an extrapolation from the rotation curve and the assumed density profile) for the Milky Way. The Galaxy is disk-dominated as expected, given that we measure $\sim80\%$ of its stellar mass to reside on cold, near-circular orbits (see Table \ref{tab:mw_struc}). We define the bulge kinematically as $|J_\phi| \leq 500$ kpc km s$^{-1}$ and measure a bulge-to-total ratio of $(B/T) = \bdratio$, a value lower than the $0.26$ of \citet{Lian2025}. We also report this ratio as a lower limit due to low orbital completeness in the inner regions where the bulge is concentrated.

\section{Discussion}\label{sec:discussion}

Having presented a new method for reconstructing the Milky Way's MCOD and its implications for the Milky Way's structure, we now compare the results of our MCOD to measurements of the Milky Way's global properties in previous literature (\S\ref{ssec:previous_lit}). We then turn to evaluating the validity of our assumptions, the regions where these assumptions break down, and the limitations of this approach (\S\ref{ssec:limitations}). Finally, we look ahead to future extensions of this work that could help resolve some of these limitations (\S\ref{ssec:future}).

\subsection{Comparison to Literature}\label{ssec:previous_lit}

No survey is able to observe the entire Galaxy, so every measurement of its stellar mass profile necessarily relies on extrapolating from an observed sub-sample of the full stellar population. Recently, this has been implemented through fitting parametric density profiles \citep{Bland-Hawthorn2016}, selection-function corrections \citep{Imig2025,Lian2025}, or orbit superposition methods \citep{Khoperskov2025I}. Dynamical tracers probe the total mass profile of the Milky Way, but with no way to disentangle the stellar component from the non-luminous component \citep[e.g.,][]{BovyRix2013}. Here, we compare the properties of the Milky Way derived from these methods with our own work.


{\it Total mass.} It is important to compare the same quantities among these different efforts to ensure that differences are physical and not definitional. Based on a \citet{Kroupa2001} IMF and an initial-final mass relation \citep{Kalirai2008,Spera2015,Hosek2020}, we report a total stellar+remnant mass of \mbaryonic{}\Msol{}, with \mtot{} \Msol{} in living stars and \mtotrem{} \Msol{} in remnants. This is about half the canonical 5--6$\times 10^{10}$ \Msol{} \citep[][]{Bland-Hawthorn2016} and below the $4 \times 10^{10}$ \Msol{} adopted by \citet{Khoperskov2025I}. This is on par with \citet{Imig2025} who report a total {\it initial} stellar mass of $5.27 \times 10^{10}$ \Msol, which they scale to a $3.8 \times 10^{10}$ \Msol{} total stellar+remnant {\it present-day} stellar mass using a relation from \citet{Zasowski2025}. These are higher than our measurement, but not substantially so, demonstrating the importance of defining {\it which} specific mass is being reported for the Milky Way. Our results are closest to \citet{Lian2025}, who also separate the present-day living and remnant masses, finding values of $2.012 \pm 0.106 \times 10^{10}$ \Msol{} and $0.598 \pm 0.020 \times 10^{10}$ \Msol{}, respectively.

{\it Local surface density.} Our living stellar mass local surface density of $\Sigma_\star(R_\odot) = \ssigmatot$ \Msol{} pc$^{-2}$ is consistent with the $25.074$ \Msol{} pc$^{-2}$ measured by \citet{Lian2025} from {\it Gaia} data. (\citet{Imig2025} measure $35.4$ \Msol{} pc$^{-2}$, although this is based on their {\it initial} stellar mass profile.) The difference in total stellar mass is not explained by a shortfall in the solar neighborhood. 

{\it Half-mass radius.} We directly measure a half-mass radius of \rhalf{} kpc, larger than the 4.12 kpc of \citet{Lian2025} and 3.98 kpc of \citet{Imig2025} (scaled from their scale length). Our larger result is largely due to the turnover in the inner regions $R \leq 5$ kpc of the Milky Way (see Figure \ref{fig:11_scale_length}). This is also what explains our lower stellar mass compared to previous studies who predict a purely exponential disk. \citet{Lian2025} also report a surface mass density profile that flattens in the inner regions using APOGEE data which probes deeper into the inner regions where {\it Gaia} is limited by extinction. In our case, at least part of this flattening reflects orbits hidden by dust, and further work is needed to determine the precise profile of the inner Galaxy. Extrapolating the well-fit exponential distribution for $5 \leq R \leq 15$ kpc to the inner regions yields $r_{1/2} = \rhalfexp$ kpc, more in line with other works as well as the local disk galaxy population (see Figure \ref{fig:15_galaxy_comp}).

{\it High-to-low-$\alpha$ ratio.} Our measurement of \hlratio{} is at the low end of published values. Recent APOGEE-based work of \citet{Khoperskov2025II} and \citet{Imig2025} report values of $0.79$ and $1.65$, respectively. Part of this is likely due to the $\alpha$-cut adopted. In this work, we define a large region of the $\afe$-$\mh$ distribution to neither disk to avoid contamination between the two populations (see Figure \ref{fig:1_data}, lower panel). Assigning the gap region to the high-$\alpha$ disk more than doubles our ratio to $1.1$. We also note that while our local high-to-low-$\alpha$ ratio of $0.27$ is consistent with previous studies \citep{Mackereth2017,Lian2022}, the global ratio is particularly sensitive to the high-$\alpha$ scale length. For example, replacing our high-$\alpha$ scale length of \rscalehia{} kpc with the $1.58$ kpc of \citet{Imig2025} yields a ratio of 0.82 (although we note that using our extrapolated scale lengths does not change our ratio substantially). Adding in stellar ages to accurately differentiate between the high- and low-$\alpha$ populations and infrared coverage of the inner regions where the high-$\alpha$ disk carries most of its mass would be the most direct path to remedying this tension (see \S\ref{ssec:limitations}).

{\it Metallicity gradient.} Fitting over $5 \leq R \leq 15$ kpc and the full vertical height, we measure a total radial gradient of \mhgradtot{} dex kpc$^{-1}$ and \mhgradloa{} and \mhgradhia{} dex kpc$^{-1}$ for the low- and high-$\alpha$ disks respectively. This agrees with the total metallicity gradient of $-0.056$\,dex\,kpc$^{-1}$ found in APOGEE DR17 \citep{Imig2023}. Comparing with the vertically-sliced radial metallicity gradients of \citet{Hayden2014}, our low-$\alpha$ gradient lies closest to their value of $-0.076$\,dex\,kpc$^{-1}$ for $0.25 \leq |z| \leq 0.5$ kpc, and our high-$\alpha$ gradient matches their midplane value of $-0.024$\,dex\,kpc$^{-1}$.

\subsection{Limitations}\label{ssec:limitations}

The accuracy of the MCOD presented in \S\ref{sec:results} rests on five primary assumptions, outlined in \S\ref{ssec:assumptions}, which we will discuss in turn:

\begin{enumerate}
    \item {\it Phase mixing.} While the Milky Way is known to not be perfectly phase-mixed, fitting a phase-mixed model is nonetheless a natural first step to understanding the global structure of the disk. For the bulk of our action-metallicity patches, the observed angle distribution for a given orbital action is well-replicated by taking a uniform angle distribution and passing it through the sample selection function (see Figure \ref{fig:5_fitting}, for example). Residuals between the observed and predicted angle distributions can serve to isolate non-phase-mixed structures in the disk, although this is beyond the scope of this paper.
    \item\label{lim:orbit} {\it Orbital coverage.} When looking at the spatial distribution of our data, it is evident that dust extinction obscures stars on the inner plane rendering certain circular orbits on the midplane near the Galactic center (i.e., low radial, vertical, and azimuthal actions) unobservable at all orbital angles. As a result, we are missing orbits (and thus stellar mass) in the inner regions, which we account for by extrapolating the disk profile to the inner regions, as shown in Figure \ref{fig:14_comparison}. We estimate we are missing $\sim 0.5-1 \times 10^{10}$ \Msol{} from missing orbits, which will be remedied by ongoing and upcoming infrared surveys.
    \item\label{lim:pot} {\it Integrable potential.} We assume an axisymmetric potential to convert to action-angle coordinates. As such, our model cannot capture non-equilibrium substructures in the Milky Way, such as the spiral arms, warp of the outer disk, and, most prominently, the inner bar. The true gravitational potential of the Milky Way is not known, and we test the effect of changing the disk mass of the adopted gravitational potential in Appendix \ref{app:potential}, finding that it does not substantially affect our results beyond $\sim 5\%$.
    \item {\it Universal IMF.} While a universal IMF is consistent with resolved stellar populations in the Galaxy \citep[see][for a full review]{Bastian2010}, deviations from a \citet{Kroupa2001} IMF have been measured in more extreme environments \citep[e.g.,][]{vanDokkum2008,Giersz2011,Baumgardt2023}. We validate our IMF-weighted isochrones by applying them to Milky Way dwarf galaxies and comparing to literature stellar mass values in Appendix \ref{app:dust_imf}. Further work could test the effect of different IMFs on the stellar mass budget of the Galaxy. 
    \item {\it Age-metallicity relation.} The most glaring omission from our MCOD, \MCOD, is stellar ages. Currently, ages only enter our approach through the age-metallicity relation, which also represents the bulk of our systematic uncertainty (see Appendix \ref{app:ages}, \S\ref{sssec:uncertainty}). Subgiant ages from {\it Gaia} DR4 or from a substantial asteroseismic sample would make it possible to add a sixth dimension to our MCOD, from \MCOD{} to $\rho_\star(\vec{J}, \tau, \mh, \afe)$.
\end{enumerate}

These limitations motivate much of the subsequent work needed to accurately and precisely measure the stellar mass density distribution of the Milky Way, which we discuss in the next section.

\subsection{Future Work}\label{ssec:future}

Much of the future work to tackle is driven by the limitations of our current methodology and data. Stellar ages, from {\it Gaia} DR4 subgiants, asteroseismic samples, or C/N abundances for giants would add a sixth dimension to our MCOD. The conversion from observed to stellar counts would then be on a star-by-star basis, rather than through a population-averaged age-metallicity relation, as done in this work. This would also improve the differentiation between high- and low-$\alpha$ stars, specifically in the outer disk where chemistry and age are less tightly correlated. 

Beyond ages, our results crucially depend on accurate and precise distance estimates, which inform the mapping from phase-space to action-angle coordinates. When using only the geometric distances of \citet{BJ2021}, we find that the inner Milky Way is drastically ``hollowed out'' compared to incorporating the spectrophotometric distances from \citet{Zhang2023}. This is likely because distant stars with low S/N are prior dominated and thus preferentially pulled towards the prior peak, closer to the Sun. Measuring accurate distances using spectrophotometric techniques or from standard candles with well-calibrated period--luminosity relations will be necessary to create large samples with reliable 6D phase-space coordinates. 

The inner-Galaxy orbits that are hidden from the optical {\it Gaia} survey will be reached by infrared surveys such as the future Roman Galactic Bulge and Galactic Plane Surveys \citep{Paladini2023,RGPS2025}, planned VLT/MOONS REDdened Milky WAY (REDWAY) survey \citep{Cirasuolo2020,Gonzalez2020}, and the ongoing SDSS-V survey \citep{Kollmeier2026}. A careful characterization of their sample selection functions will be imperative to accurately map the completeness-corrected population of the inner Milky Way \citep[see e.g.,][]{Lucey2026}. Most immediately, combining {\it Gaia} DR4 with the SDSS-V Galactic Genesis survey is the most promising avenue for complete orbital coverage.

From this MCOD, one can also probe the precise dynamical structure of the Milky Way. Non-uniformity in the angle distribution can be due to either selection effects, an incorrect potential, or non-phase-mixed structures. In Appendix \ref{app:potential}, changing the potential disk mass changes the goodness-of-fit of our modeled angle distribution. One could imagine maximizing the angle distribution's goodness-of-fit over a family of potentials to constrain the Milky Way's gravitational potential from a stellar sample and its corresponding selection function. Similarly, the axisymmetric MCOD inferred in this work can be used to study dynamical sub-structures in the disk, either by passing the reconstructed axisymmetric MCOD back through the selection function and comparing with the observed sample or by looking at residuals in the angle distribution. From this, one could isolate the bar, the warp of the outer disk, spiral structure, and other non-axisymmetric features.

Finally, the MCOD presented can be computed directly from any galactic simulation snapshot, without needing mock observations, luminosity weighting, dust modeling, or inclination corrections. The metallicity distribution function (Figure \ref{fig:7_cmdf}), angular momentum distribution (Figure \ref{fig:8_jphi}), circularity distribution (which can be easily computed from our MCOD; see Data Availability below), and radial and vertical profiles (Figures \ref{fig:11_scale_length} and \ref{fig:13_vertical}) are all quantities that are directly comparable with simulated Milky Way analogues \citep[e.g.,][]{Pillepich2018,Hopkins2023}.

\section{Conclusions}\label{sec:conclusion}

In this work, we have presented a method for constructing the mass-density distribution of Milky Way stars as a function of orbit and chemical abundance from a sample of $\sim11$ million giant stars from {\it Gaia} DR3. Our main conclusions are summarized as follows:

\begin{itemize}
    \item We measure the initial stellar mass of the Milky Way to be \mtotinit{}\Msol{}. Of this, \mtot{}\Msol{} is present-day living stellar mass, with an additional \mtotrem{}\Msol{} in stellar remnants. \mloa{}\Msol{} of the living stellar mass is from the chemically-defined low-$\alpha$ disk and \mhia{}\Msol{} from the high-$\alpha$ disk, implying a high-to-low-$\alpha$ ratio of \hlratio. The remaining \mgap{}\Msol{} lies in the intermediate-$\alpha$ or metal-poor region, which we assign to neither population. Counting it as high-$\alpha$ would raise the high-to-low-$\alpha$ ratio to 1.1.
    \item We measure the Milky Way's MDF (see Figure \ref{fig:7_cmdf}). The high-$\alpha$ population dominates $\mh \lesssim -0.5$, with $\langle \mh \rangle_{\rm hi\alpha} = \mhhia$, while the low-$\alpha$ population dominates for \mh{} above solar values, with $\langle \mh \rangle_{\rm lo\alpha} = \mhloa$. We observe a steep metallicity gradient in the low-$\alpha$ disk of $\mhgradloa$ dex/kpc. The mass-weighted mean metallicity of the Galaxy is $\mh = \mhtot$.
    \item $\sim80\%$ of the stellar mass of the Galaxy is on dynamically cold orbits ($\eta > 0.8$). The mass-weighted angular momentum is $\overline{J_\phi} = \JphiMW$ kpc km s$^{-1}$, and this represents the first mass-weighted measurement from a sum of orbits. The Milky Way is a disk-dominated galaxy, as shown on the $j_\star$--$M_\star$ relation (see Figure \ref{fig:15_galaxy_comp}, right panel).
    \item The reconstructed disk has an exponential scale length of \rscale{} kpc, fit for $5 \leq R \leq 15$ kpc. The low-$\alpha$ disk is more extended than the high-$\alpha$ disk, with scale lengths of \rscaleloa{} kpc and \rscalehia{} kpc, respectively. 
    \item We note a turnover in the radial density profile inside of $\sim5$ kpc, the observational edge of cold, on-plane, circular orbits for the optical {\it Gaia} survey. Comparing with \citet{Lian2025} and an extrapolated exponential profile, we estimate that $\sim30\%$ of the stellar mass lies on these unobservable orbits, concentrated interior to 5 kpc. This is an unavoidable limitation of an optical survey such as {\it Gaia}.
    \item Both chemically-defined populations exhibit vertical flaring, with the vertical half-mass radius rising for $R \gtrsim 5$ kpc. The low-$\alpha$ disk flares more steeply than the high-$\alpha$ disk, and this is the clearest mass-weighted, completeness-corrected measurement of the flaring of the Galactic disk.
    \item Our results imply that the Milky Way is home to at least $\sim 65$ billion living stars, $\sim 6$ billion white dwarfs, $\sim 180$ million neutron stars, and $\sim 160$ million black holes. Each giant in our sample thus represents, on average, $\sim6,000$ unseen living stars.
\end{itemize}

Ongoing and future surveys such as {\it Gaia} DR4, Roman, VLT/MOONS, and SDSS-V will continue to extend our view of the inner and outer reaches of the Milky Way. As showcased in this work, well-characterized selection functions will be essential companions to these stellar catalogs for constructing a complete census of our Galaxy's stars and the rich evolutionary history encoded within.

\section*{Data Availability}

The files containing our MCOD, \MCOD, and associated uncertainties are available on Zenodo: \href{https://zenodo.org/records/24668093}{https://zenodo.org/records/24668093}.

The code required to reproduce the sample selection function and all the figures in this work is available on GitHub: \href{https://github.com/camchiu/angles}{https://github.com/camchiu/angles}.

\section*{Acknowledgments}

We thank Khyati Malhan, Tristan Cantat-Gaudin, Charlie Conroy, and Greg Green for edifying conversations that improved the quality of this work.

This work presents results from the European Space Agency (ESA) space mission Gaia. Gaia data are being processed by the Gaia Data Processing and Analysis Consortium (DPAC). Funding for the DPAC is provided by national institutions, in particular the institutions participating in the Gaia MultiLateral Agreement (MLA). The Gaia mission website is \href{https://www.cosmos.esa.int/gaia}{https://www.cosmos.esa.int/gaia}. The Gaia archive website is \href{https://archives.esac.esa.int/gaia}{https://archives.esac.esa.int/gaia}.

This research has made use of the \href{https://svo2.cab.inta-csic.es/theory/fps/}{SVO Filter Profile Service} ``Carlos Rodrigo'', funded by MCIN/AEI/10.13039/501100011033/ through grant PID2023-146210NB-I00.

Support for this work was provided by NASA through the NASA Hubble Fellowship grant HST-HF2-51600.001-A awarded by the Space Telescope Science Institute, which is operated by the Association of Universities for Research in Astronomy, Incorporated, under NASA contract NAS5-26555.

\software{Agama \citep{Vasiliev2019}, Astropy \citep{astropy}, Astroquery \citep{astroquery}, dustmaps \citep{dustmaps}, Gaiaunlimited \citep{CG2023}, gala \citep{gala}, h5py \citep{h5py}, Healpy \citep{Zonca2019}, IPython \citep{ipython}, Jupyter (\href{https://www.jupyter.org}{jupyter.org}), Matplotlib \citep{matplotlib}, NumPy \citep{numpy}, pandas \citep{pandas}, SciPy \citep{scipy}, SPISEA \citep{Hosek2020}. This research has made use of NASA's Astrophysics Data System. \\ \indent Anthropic’s Claude large language model (LLM) was used for code revision, optimization, and debugging as well as to assist with proofreading and auditing the internal consistency of the manuscript. No part of this manuscript was written by an LLM; suggested edits were reviewed and adopted by the authors at their discretion. The authors take full responsibility for the content of this work, and all scientific conclusions are the authors' own.}

\facilities{Gaia}

\bibliography{bib}
\bibliographystyle{aasjournal}

\appendix

\section{Stellar ages}\label{app:ages}

Essential to our modeling technique is matching the stellar properties of our sampled model population to our stellar dataset (see Figure \ref{fig:2_schematic}). For each chemical bin (\mh{}, \afe{}), we select a MIST isochrone at the bulk metallicity, \mh{}, of the bin and infer the age of the bin from an age-metallicity relation divided into high- and low-$\alpha$ populations.

\begin{figure}[ht!]
    \includegraphics[width = \columnwidth, trim=0cm 0cm 0cm 0cm]{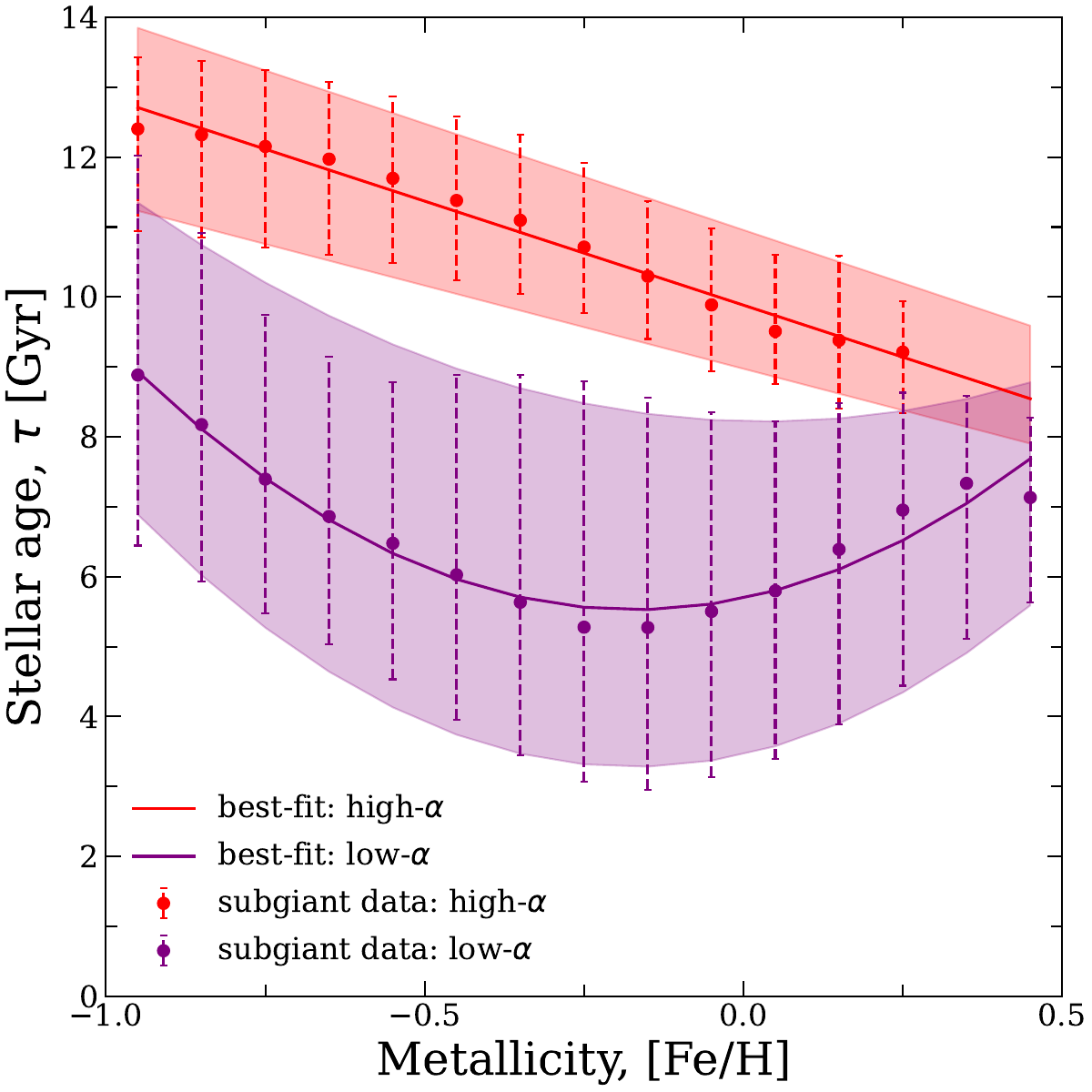}
    \caption{The stellar age-metallicity relation empirically determined from age and metallicity measurements of subgiants from \cite{Xiang2022}. Note that the error bars correspond to the 16th and 84th percentile spread in the ages of the subgiant population. This is used to determine the corresponding isochrone for each action-metallicity patch (\S\ref{sssec:practical}) as well as the uncertainties in stellar mass for each bin (\S\ref{sssec:uncertainty}).}
    \label{fig:age_fit}
\end{figure}

The age-metallicity relation is determined empirically from subgiant ages and metallicities measured by \citet{Xiang2022}. We separate the low- and high-$\alpha$ subgiant populations using the cut described in \cite{Chandra2024}. Each population is binned in 0.1 dex metallicity bins, and we fit the median age of each bin as a function of metallicity. We fit a linear relation to the high-alpha population and a quadratic function to the low-alpha population (see Figure \ref{fig:age_fit}). The 16th and 84th percentile of each bin are also fit to determine the spread in the age distribution for each chemical bin. These upper and lower bounds are used to determine the uncertainties in mass for each action-metallicity patch (\S\ref{sssec:uncertainty}).

As shown in the lower panel of Figure \ref{fig:1_data}, we only differentiate between the low- and high-$\alpha$ disk for stars with $\mh > -1$. For stars with $\mh \leq -1$, we assign them all ages of $13 \pm 1$ Gyr. We assign stars in the chemical gap between the two disks to the low-$\alpha$ age-metallicity relation. These ages along with their corresponding bulk metallicity and alpha abundance set the \texttt{MIST} isochrones used in our modeling \citep[][see \S\ref{sssec:practical}]{Dotter2016}.

\section{Dust map \& IMF-weighted isochrone validation}\label{app:dust_imf}

\begin{figure}[ht!]
\includegraphics[width = \columnwidth, trim=0cm 0cm 0cm 0cm]{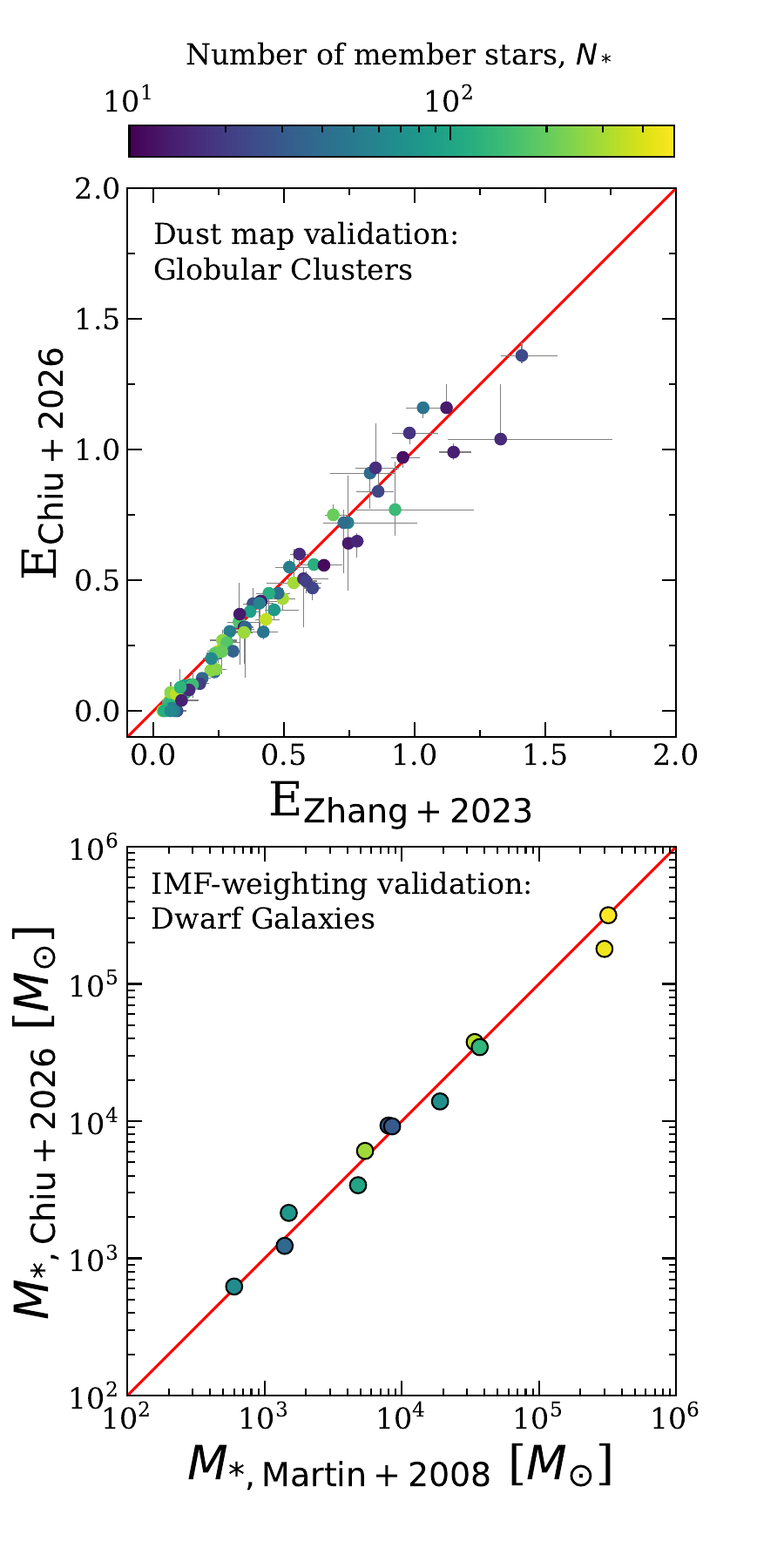}
\caption{{\it Upper panel:} Comparison of reddening values for globular clusters derived from the 3D dust map of this work (\S\ref{ssec:dust}) and that measured by \citet{Zhang2023}. The red line denotes the one-to-one line; most of the globular clusters in our sample fall near this line. {\it Lower panel:} Comparison of the stellar mass of dwarf galaxies from the IMF-weighted isochrones of this work (\S\ref{ssec:inference}) and that measured by \citet{Martin2008}. The red line denotes the one-to-one line; the dwarf galaxies for which we measure masses sit very close to this line.}
\label{fig:A2_A3}
\end{figure}

Accounting for dust extinction is an integral component of our selection function, which is composed of apparent magnitude cuts in multiple passbands. The dust map we use is composed of three rescaled maps to achieve full-sky coverage. We use the reddening $E$ of these spliced maps to determine the extinction $A_X$ in each passband $X$ (\S\ref{ssec:dust}). To test the validity of our dust map, we determine the reddening values of the globular clusters cataloged by \citet{Harris1996} from our dust maps by querying each cluster from its on-sky location and distance. We then compare these values to the extinction measured by \citet{Zhang2023}, who jointly predict the stellar parameters, distances, and reddening values of stars from {\it Gaia} XP spectra. We use the globular cluster membership probabilities from the \citet{Vasiliev2021} catalog of {\it Gaia} EDR3 stars, selecting stars with $P_{\rm mem} \geq 0.5$, and compare the median extinction for each globular cluster to our values. As shown in the upper panel of Figure \ref{fig:A2_A3}, the reddening values derived from our dust map closely match those measured from individual stars in the \citet{Zhang2023} catalog.

The conversion from star counts to stellar mass is only possible with our IMF-weighted isochrones. To test our IMF weights, we apply our stellar mass inference methods to the twelve dwarf galaxies in \citet{Martin2008}. We match each to a corresponding isochrone, apply the same magnitude cuts as \citet{Martin2008} (which serve as our ``selection function''), and convert from the number of stars to stellar mass via our IMF-weighted isochrones. As shown in the lower panel of Figure \ref{fig:A2_A3}, the stellar mass values measured from our IMF-weighted isochrones closely match those measured in \citet{Martin2008}.

\section{Sensitivity to potential}\label{app:potential}

In our analysis, we use the \texttt{MWPotential2022} from \texttt{gala} \citep{gala}, whose stellar disk is modeled as a three-component Miyamoto-Nagai disk with total mass $4.77 \times 10^{10}$~\Msol{}. This is used to transform our stellar dataset to action-angle coordinates and to generate torus-mapped positions for each action-metallicity patch that are then passed through our selection function.

To determine the sensitivity of our method to the gravitational potential chosen, we rerun our method using a double-disk mass potential, where the mass of each component of the disk is doubled, and a halved-disk mass potential, where the mass of each component of the disk is halved. We re-transform our data into action-angle coordinates based on these new potentials and re-run our methods outlined in \S\ref{sec:methods} with these new potentials. The doubled-disk mass potential increases the total stellar mass by $\sim30\%$ (to $2.73 \times 10^{10}$ \Msol{}) and the halved-disk mass potential decreases the total stellar mass by $\sim5\%$ (to $2.0 \times 10^{10}$ \Msol{}) compared to our original potential.

This method offers the advantage that our results are less sensitive to the choice of potential since the gravitational potential enters as a second order effect---to map between phase-space and action-angle coordinates---rather than as a distribution to fit the data to. Doubling the disk mass of the potential does not equate to a doubled inferred stellar mass. This is not the case for methods that use, for example, Schwarzschild modeling to determine the properties of the Milky Way \citep[e.g.,][]{Khoperskov2025I}. We also emphasize that doubling the potential disk mass to $\sim 10 \times 10^{10}$ \Msol{} is particularly extreme as it lies well above literature estimates of $2-6 \times 10^{10}$ \Msol{} for the disk mass \citep[e.g.,][Chiu+2026]{Bland-Hawthorn2016,Lian2025,Imig2025}. Since plausible potentials lie between the halved and original potential, the systematic uncertainty from our choice of potential is likely closer to 5\%. 

We additionally check the goodness of fit of our predicted angle distribution with the observed angle distribution for the different potentials. For each action-metallicity patch, we determine the $\chi^2$ statistics between the observed and predicted projected 1D angle distributions, $\theta_r, \theta_z, \theta_\phi$. Summed over all patches, $\chi^2_{\theta_r}$ increases by a factor of greater than 10 and $\chi^2_{\theta_z}, \chi^2_{\theta_\phi}$ increase by a factor of $1-2$. This is because a population in equilibrium only has uniformly distributed angles in the potential it actually orbits in; in a too massive potential, stars on circular orbits will pile up near the radial apocenter, and in a too light potential, stars will pile up near the radial pericenter. In addition to validating our potential choice, from this exercise one could imagine extending this to fit the gravitational potential using the goodness-of-fit of the observed and predicted angle distributions (to the extent that one trusts the accuracy of the sample selection function).

\end{document}